\documentclass[
reprint,
prb,
amsmath,
nofootinbib,
amssymb,
bibnotes
]{revtex4-2}

\usepackage{booktabs}

 \newcommand{\br} { {\boldsymbol{r}}}

 \newcommand{\llangle}{{\langle \! \langle}}
 \newcommand{\rrangle}{{\rangle \! \rangle}}

\newcommand{\eqnref}[1]{Eq.~(\ref{#1})}
\newcommand{\figref}[1]{Fig.~\ref{#1}}

\usepackage{graphicx}

\usepackage[breaklinks, colorlinks, citecolor=NavyBlue,linkcolor=NavyBlue,urlcolor=NavyBlue]{hyperref}

\usepackage[usenames,dvipsnames, pdftex]{xcolor}

\newcommand{\IISc}{Department of Physics, Indian Institute of Science, Bengaluru 560012, India}
\begin{document}
\raggedbottom
\title{Phase Transition in the Fully Packed Dimer-Loop Model on Random Lattices}
\author{Hiranmay Das}\email{hiranmayd@iisc.ac.in}
\affiliation{\IISc}
\begin{abstract}
The fully packed dimer-loop model, in which every site of a lattice is either covered by a dimer or visited by a loop, describes the low-temperature physics of a class of frustrated spin-$1$ magnets. On the square, honeycomb, triangular and kagome lattices it has an Ising transition at a dimer fugacity $w_c$ that lies close to half the coordination number $z$. To test whether the relation $w_c\approx z/2$ also holds for the mean coordination number $\bar z$ when $z$ varies from site to site, and whether the transition survives disorder, we study the model on random Delaunay and Voronoi lattices using worm Monte Carlo simulations. Both lattices host the transition, with exponents close to the Ising values. On the Voronoi lattice $w_c=1.5015(5)$ lies within about $0.1\%$ of $z/2$, whereas on the Delaunay lattice $w_c=2.867(3)$ lies about $4\%$ below half the mean coordination number. The critical fugacity varies from one random graph to another, and the spread of these values decreases with the linear size $L$ of the graph as $L^{-1}$, as for uncorrelated disorder, so that the marginal Harris criterion applies. We also find that the model has no transition on the truncated trihexagonal lattice in the whole range of fugacity studied.
\end{abstract}

\maketitle

\section{Introduction}\label{sec:Intro}

Local constraints are among the central organizing principles in the physics of frustrated magnets. When a magnet cannot satisfy all of its interactions at once, its classical ground states are often extensively degenerate~\cite{Wannier1950,Balents2010}, and at low temperatures the system, instead of ordering, explores a large set of states selected by a local rule. Very often this rule is most transparently expressed as a dimer model on a related lattice. For example, the ground states of the triangular-lattice Ising antiferromagnet are, up to a global spin flip, in one-to-one correspondence with the dimer coverings of the honeycomb lattice~\cite{Blote1982}, and frustrated Ising magnets in a transverse field reduce at low energies to quantum dimer models~\cite{Moessner2000}. Similarly, the low-energy states of pyrochlore spin ice~\cite{Bramwell2001,Castelnovo2008} obey a closely related local constraint~\cite{Isakov2004,Henley2010}. Starting from the exact solution on the square lattice~\cite{Kasteleyn1961,Temperley1961,Fisher1961}, classical dimer models and their quantum counterparts~\cite{Rokhsar1988,Moessner2001,Moessner2011} have thus become a standard language for such constrained systems.

\begin{figure}[t]
  \centering
  \includegraphics[width=\columnwidth]{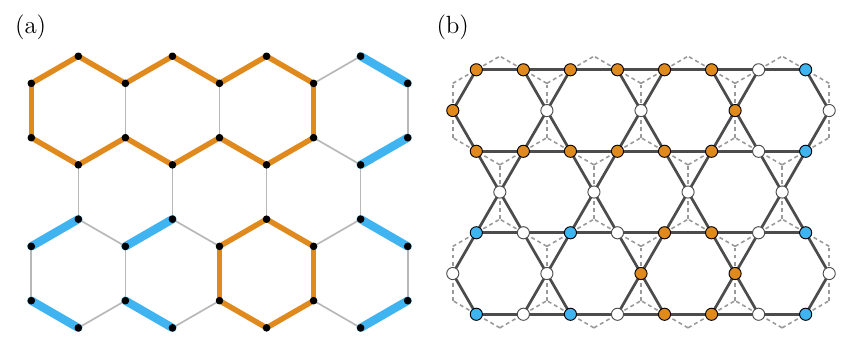}
  \caption{(a) A fully packed dimer-loop configuration on a patch of the honeycomb lattice. Every site is either covered by one dimer (thick sky-blue bonds) or visited by one loop (thick orange bonds), and thin gray lines are empty bonds. (b) The same state of the spin-$1$ model on the kagome lattice (solid dark gray lines), whose sites sit on the bonds of the honeycomb lattice (thin gray dashed lines). A dimer corresponds to the spin component $S^z=-1$ (filled sky-blue circles), a loop segment to $S^z=0$ (filled orange circles) and an empty bond to $S^z=+1$ (open circles), so that the spins on every triangle add up to $m_v=z_v-2=1$, where $z_v=3$ is the coordination number of the honeycomb site $v$ at its center.}
  \label{fig:model}
\end{figure}

A notable recent example of such a constrained model is the fully packed dimer-loop model, which Kundu and Damle~\cite{Kundu2025} showed to describe the low-temperature physics of a class of frustrated spin-$1$ antiferromagnets on the kagome and planar pyrochlore lattices. In a configuration of this model, every site of the lattice is either covered by exactly one dimer or visited by exactly one loop (see \figref{fig:model}). The loops are closed and do not intersect, and each loop passes through at least three sites. Every dimer carries a weight $w$, the dimer fugacity, so that the partition function is
\begin{equation}
    Z = \sum_{\mathcal{C}} w^{n_d(\mathcal{C})},
    \label{eq:Z_intro}
\end{equation}
where $n_d(\mathcal{C})$ is the number of dimers in the configuration $\mathcal{C}$. At $w=0$ only loops remain and the model reduces to the fully packed loop model with loop weight one~\cite{Domany1981,Nienhuis1982,Blote1994}, whereas in the limit $w\to\infty$ only dimers remain and every site is covered by exactly one dimer.

On the square, honeycomb, triangular and kagome lattices, the model has a phase transition between these two limits at a critical fugacity $w_c$, which is seen most clearly in the statistics of loop sizes: for $w<w_c$ long loops proliferate, while for $w>w_c$ the dimers dominate and the loops remain short~\cite{Kundu2025,Pandey2026a}. On the bipartite square and honeycomb lattices the transition occurs at $w_c=2.0000(3)$ and $w_c=1.5321(3)$~\cite{Kundu2025,Pandey2026b}, and on the non-bipartite triangular and kagome lattices at $w_c=3.0015(3)$ and $w_c=1.9315(2)$~\cite{Pandey2026a,Pandey2026b}, respectively. In all four cases the correlation-length exponent $\nu$ and the fractal dimension of the largest loops agree with the two-dimensional Ising values $\nu=1$ and $11/8$~\cite{Kundu2025,Pandey2026a}, and an Ising effective theory of the transition has since been constructed~\cite{Pandey2026b}. Phase transitions had been found earlier in a related model that contains monomers in addition to dimers and loops~\cite{Li2015}, and the fully packed model has also been studied in three dimensions~\cite{Kundu2026}. Although the critical fugacity is not a universal quantity, the four values in two dimensions follow a simple pattern: all of them lie close to $z/2$, where $z$ is the coordination number of the lattice ($z=4$, $3$, $6$ and $4$, respectively). The agreement is not exact (the honeycomb and kagome values differ from $z/2$ by about $2\%$ and $3\%$), and we are not aware of any argument for it. In three dimensions the relation does not hold, since $w_c$ exceeds $z/2$ by about $40\%$ on the cubic and diamond lattices~\cite{Kundu2026}.

These observations pose several interesting questions. Does the relation $w_c\approx z/2$ also hold when the coordination number varies from site to site, with $z$ replaced by its mean value $\bar z$? A lattice of this kind is necessarily disordered, which leads to a second question: does the transition survive the disorder, and if it does, is its universality class unchanged?

The standard tool to address the second question is the Harris criterion~\cite{Harris1974} (for reviews, see Refs.~\cite{Vojta2006,Vojta2019}). The argument compares two small quantities in a region whose linear size is the correlation length $\xi$. Disorder shifts the local critical point of such a region away from the average one, and for spatially uncorrelated disorder in $d$ dimensions this shift decreases as $\xi^{-d/2}$, by the central limit theorem, while the distance from the critical point decreases as $\xi^{-1/\nu}$. If $d\nu>2$, the local shifts become negligible as the transition is approached and the clean critical behavior is stable. If $d\nu<2$, the shifts eventually dominate and the disorder changes the critical behavior, since the correlation-length exponent of a disordered system has to satisfy $d\nu\geq2$~\cite{Chayes1986}. This is, however, only a linear stability analysis of the clean critical point, and it becomes inconclusive precisely when the two quantities decrease at the same rate. The dimer-loop transition is exactly in this situation: with $\nu=1$ in $d=2$, we have $d\nu=2$, and whether weak disorder grows or dies out is then decided by higher-order effects that the argument does not capture. The two-dimensional random-bond Ising model, in which the couplings are random, is the classic example of this marginal situation, and there a field-theoretic calculation was required to show that the disorder is marginally irrelevant and modifies the critical behavior only through logarithmic corrections~\cite{Dotsenko1983,Shankar1987,Ludwig1987}. Although the dimer-loop transition is described by an Ising effective theory~\cite{Pandey2026b}, it is not known how the disorder of the underlying lattice enters that theory, and the random-bond Ising result cannot simply be carried over.

Random lattices add a further complication, because their disorder is not uncorrelated. On lattices built from the Delaunay triangulation of randomly placed points or from its dual Voronoi tessellation~\cite{Okabe2000,Christ1982}, all couplings are equal and the randomness lies entirely in the connectivity. Barghathi and Vojta pointed out that this topological disorder is special~\cite{Barghathi2014}. For a periodic triangulation, Euler's relation fixes the mean coordination number to be exactly six, so the coordination number averaged over a block of linear size $\lambda$ can deviate from six only through the cells cut by the block boundary, and these deviations decrease as $\lambda^{-3/2}$ rather than as $\lambda^{-d/2}=\lambda^{-1}$. They generalized the Harris criterion to $a\nu>1$, where $a$ is the exponent with which the disorder averaged over a block of size $\lambda$ decays as $\lambda^{-a}$. Uncorrelated disorder has $a=d/2$ and gives back $d\nu>2$. If the local critical point is controlled by the block-averaged coordination number, then $a=(d+1)/2$, and the criterion takes the Harris--Luck form $(d+1)\nu>2$~\cite{Luck1993,Barghathi2014}, so that a transition with $\nu=1$ is stable. This explains why several transitions that violate the Harris criterion keep their clean behavior on Voronoi--Delaunay lattices~\cite{Oliveira2008,Barghathi2014}, and it agrees with simulations of the Ising model on random Delaunay and Voronoi lattices~\cite{Janke1994,Schrauth2019}. This conclusion rests, however, on the assumption that the mean coordination number is what matters. Euler's relation constrains only that mean, whereas other local properties of the lattice, such as the spread of coordination numbers within a block, are not constrained and fluctuate like ordinary uncorrelated disorder. Indeed, the modified criterion does not always predict the observed behavior~\cite{Schrauth2018a,Schrauth2018b}. For the dimer-loop model this issue is particularly delicate. Since its critical fugacity appears to track the coordination number, the lattice disorder couples directly to the local critical point, but it may do so through the full local structure of the graph rather than through the mean coordination number alone. These developments lead to the specific questions that we address in this paper: Which fluctuations of a random lattice control the dimer-loop transition? Is the relevant stability criterion the Barghathi--Vojta one or the marginal Harris criterion? And does the critical fugacity remain close to $\bar z/2$ when the coordination number is random?

\begin{figure*}[t]
  \centering
  \includegraphics[width=0.48\textwidth]{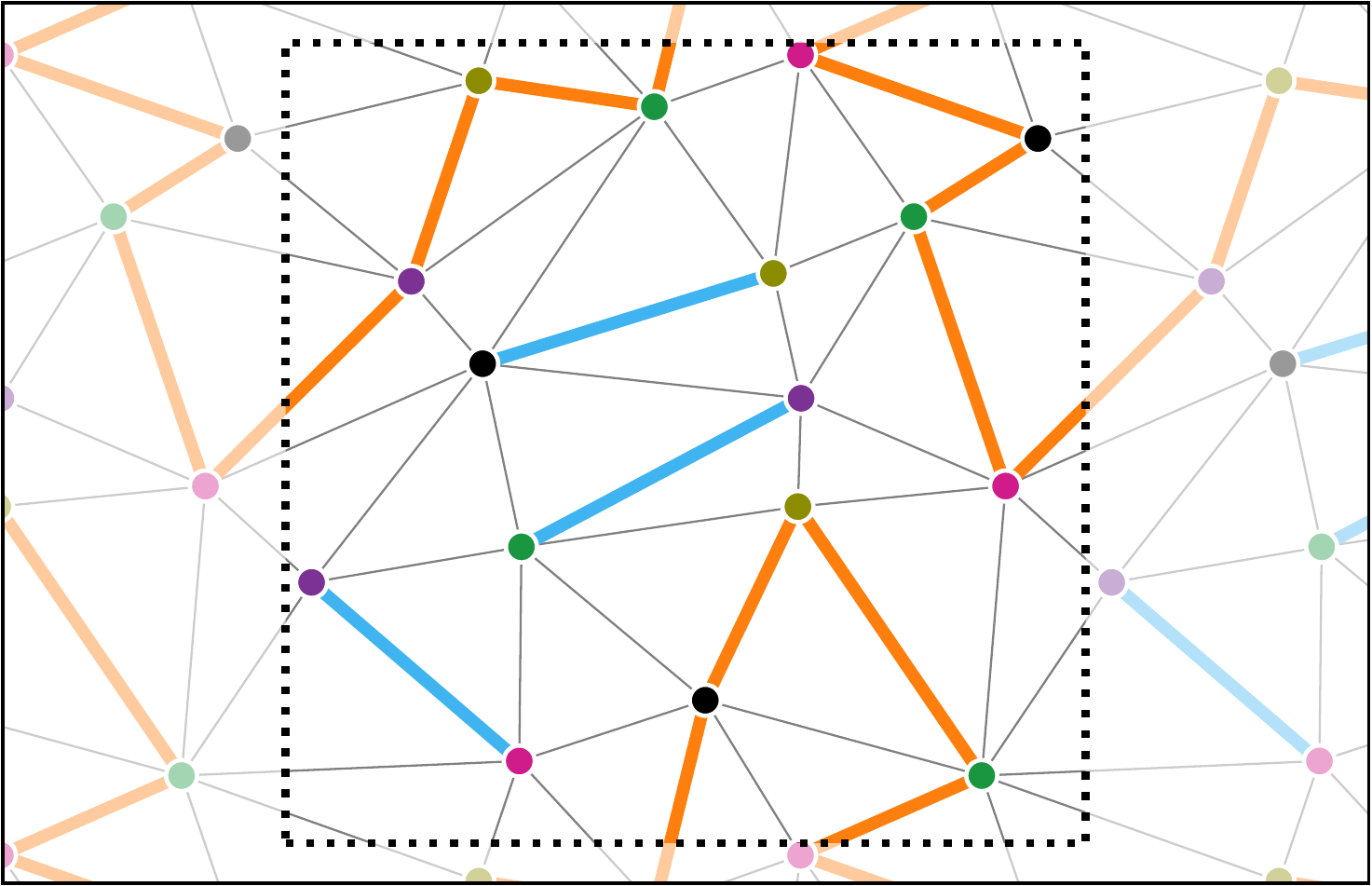}\hfill
  \includegraphics[width=0.48\textwidth]{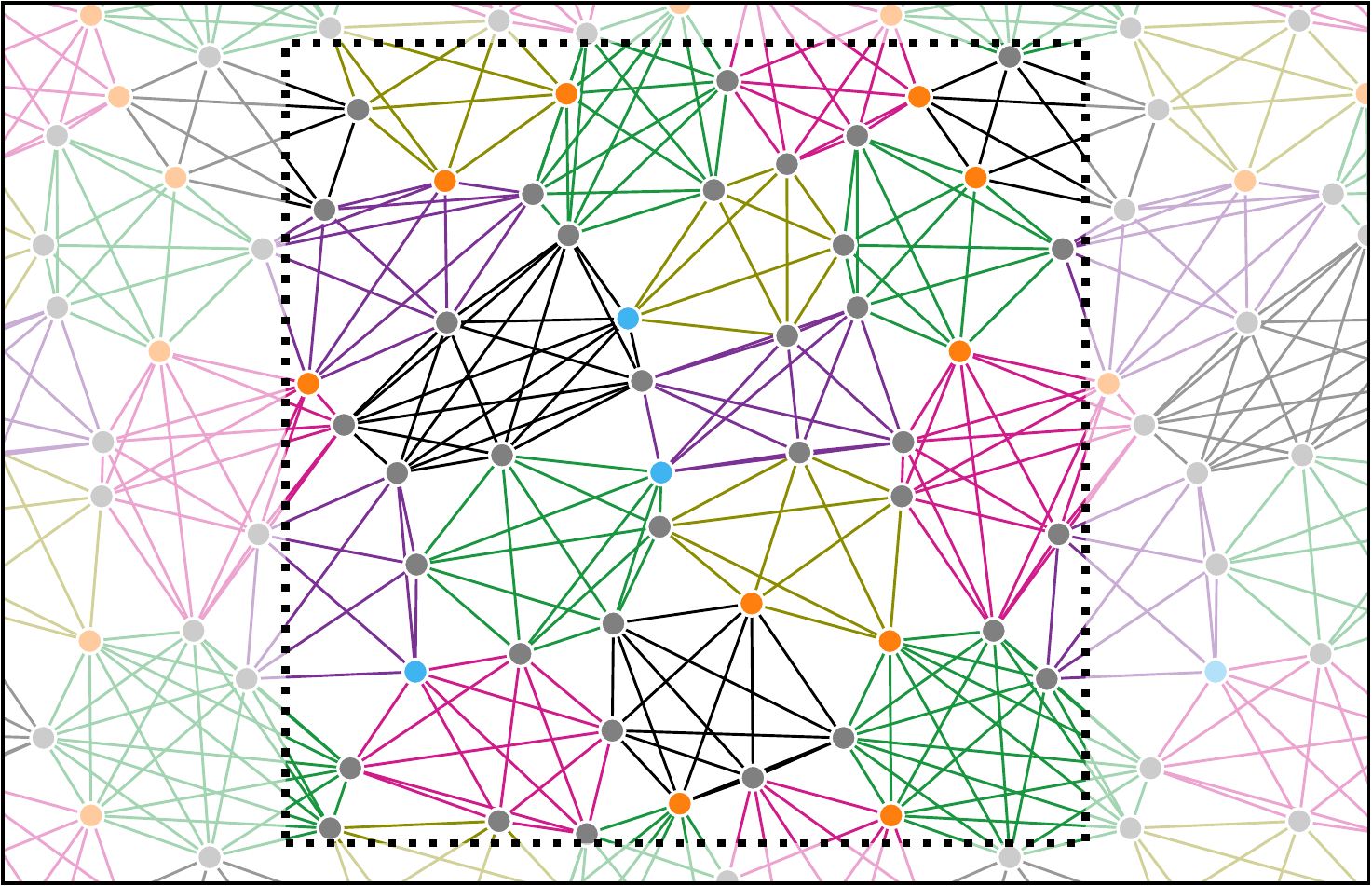}\\[2pt]
  \makebox[0.48\textwidth]{(a)}\hfill\makebox[0.48\textwidth]{(b)}\\[6pt]
  \includegraphics[width=0.48\textwidth]{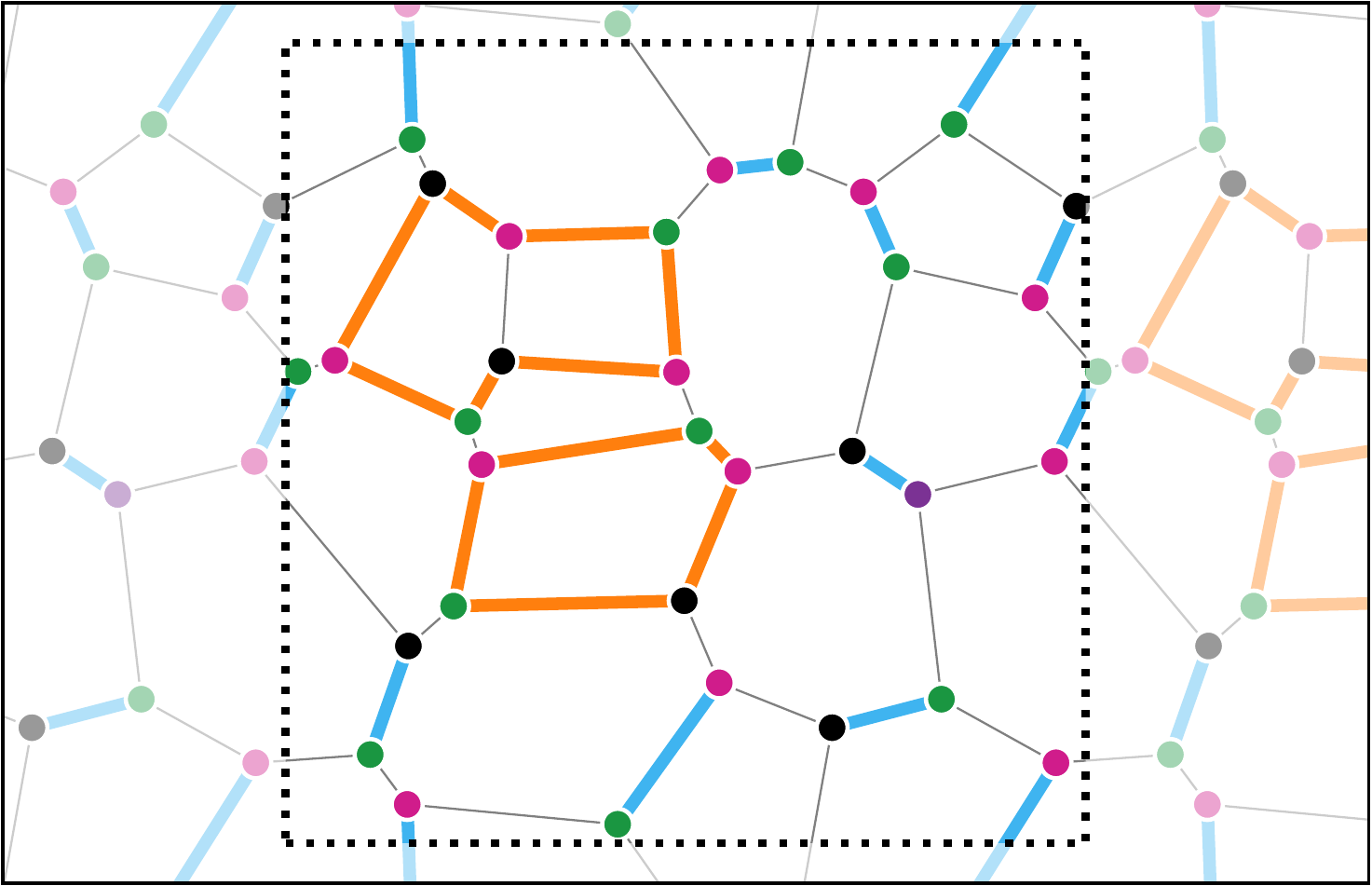}\hfill
  \includegraphics[width=0.48\textwidth]{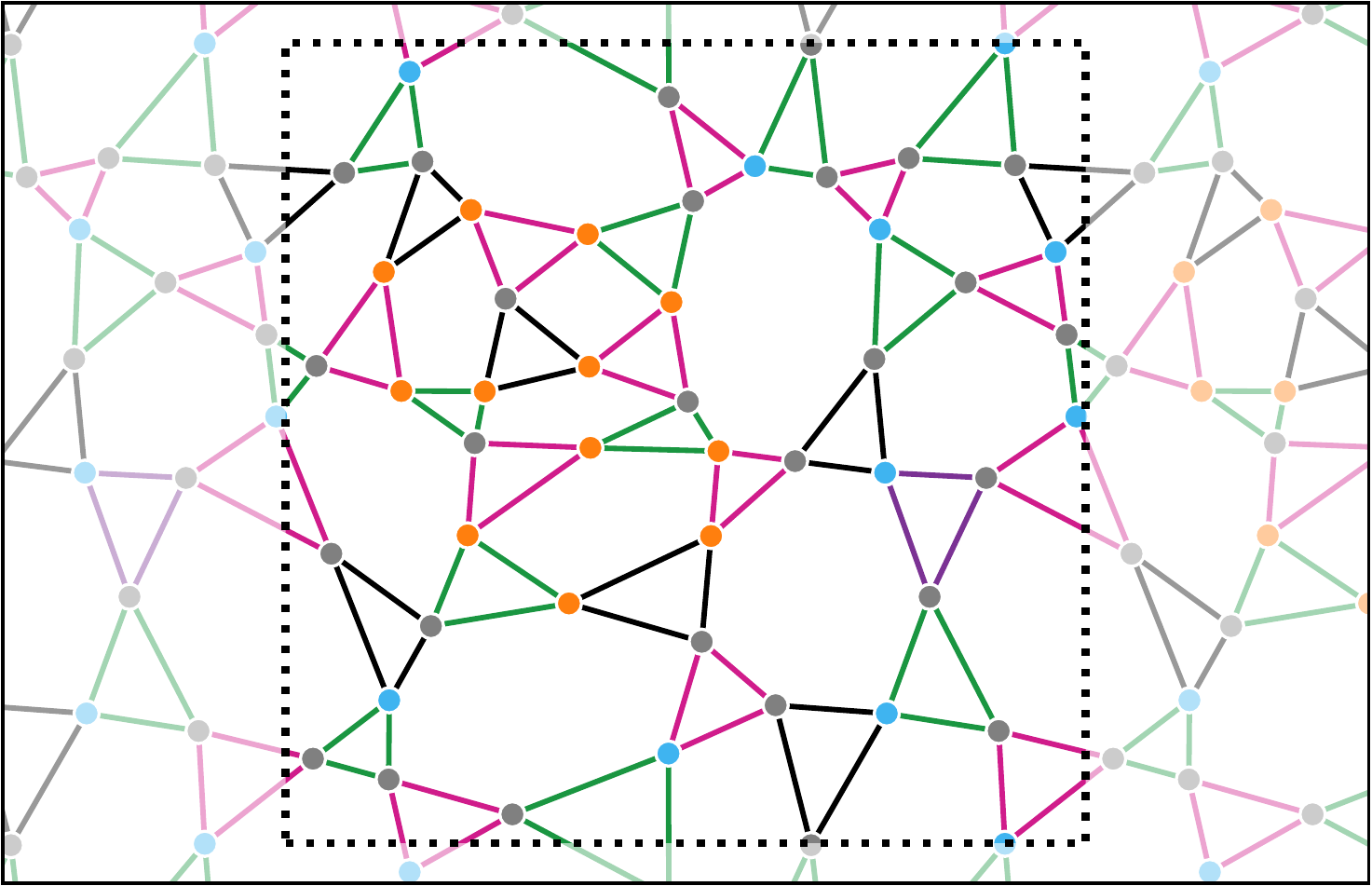}\\[2pt]
  \makebox[0.48\textwidth]{(c)}\hfill\makebox[0.48\textwidth]{(d)}
  \caption{Examples of dimer-loop configurations on a periodic random Delaunay graph with $16$ sites (a) and on a periodic random Voronoi graph with $32$ sites (c), and the corresponding line graphs (b) and (d). In each panel, the actual lattice is the part inside the dotted square, and the faded part outside the square only shows its periodic images. Dimers are thick sky-blue lines, loop segments thick orange lines, and empty bonds thin gray lines. Each bond of the original graph is a node of the line graph, colored sky blue (dimer), orange (loop segment) or gray (empty). The sites of the original graph are drawn in different colors, and each site becomes a cluster of mutually connected nodes of the line graph whose edges carry the color of that site. For clarity, we show graphs in which the sites are well separated.}
  \label{fig:configs}
\end{figure*}

With these motivations, in this paper, we study the fully packed dimer-loop model on two random planar lattices: periodic Delaunay triangulations of Poisson-distributed points and their dual Voronoi lattices (see \figref{fig:configs}). The two lattices are complementary. On the Delaunay lattice every face is a triangle, but the coordination number varies from site to site, typically between $3$ and $10$, with a mean of exactly $6$ and a variance of about $1.78$. On the Voronoi lattice every site has coordination number $3$, but the faces are random polygons. The Voronoi case is also physically natural: its line graph is a random lattice of corner-sharing triangles, so the model on it describes an amorphous version of the spin-$1$ kagome magnet of Ref.~\cite{Kundu2025}. Random networks of this kind have long served as models of amorphous solids~\cite{Zachariasen1932,Weaire1971}, and they are now widely used to study amorphous topological phases~\cite{Agarwala2017,Mitchell2018,Marsal2020} and amorphous spin liquids~\cite{Cassella2023,Grushin2023}. For dimer models, the effect of disorder has been studied on lattices from which sites are removed at random~\cite{Bhola2022}.

We address these questions using worm-algorithm Monte Carlo simulations~\cite{Prokofev2001,Syljuasen2002,Alet2005,Sandvik2006}, in the form developed for this model in Refs.~\cite{Kundu2025,Pandey2026a}, which also applies to graphs with odd cycles. We find that both random lattices host the transition, with critical exponents close to the two-dimensional Ising values. The critical fugacity is very close to $z/2$ on the Voronoi lattice, but it lies clearly below half the mean coordination number on the Delaunay lattice. To identify the relevant criterion, we measure how much the critical fugacity varies between individual random graphs of the same linear size $L$. This spread decreases as $L^{-1}$, as for uncorrelated disorder, and most of it follows the variance of the coordination number of the Delaunay sites, which Euler's relation does not constrain. The relevant criterion is therefore the original, marginal Harris criterion. Finally, to see how general the relation $w_c\approx z/2$ is, we also simulate the model on the seven Archimedean lattices~\cite{Grunbaum1987} on which, to our knowledge, it has not been studied before, and we find that the relation fails on some of them.

\section{Model}\label{sec:Model}
Following Ref.~\cite{Kundu2025}, the dimer-loop model on a graph $\mathcal{G}=(V,E)$, with sites $v\in V$ and bonds $e\in E$, can be obtained from an anisotropic spin-$1$ antiferromagnet whose spins $\mathbf{S}_e$ sit on the bonds of $\mathcal{G}$, that is, on the sites of its line graph. We denote the number of sites by $N=|V|$, and the coordination number of the site $v$, which is its degree in the graph, by $z_v$. For the honeycomb lattice the line graph is the kagome lattice (\figref{fig:model}). The spins on the $z_v$ bonds that meet at a site $v$ of $\mathcal{G}$ form a cluster $K_v$ (a triangle of the kagome lattice), in which every pair of spins interacts. The Hamiltonian is
\begin{equation}
\begin{split}
    H &= \sum_{v}\sum_{\langle e,e'\rangle \in K_v}\left[J S_e^zS_{e'}^z + J_\perp \left(S_e^xS_{e'}^x + S_e^yS_{e'}^y\right)\right] \\ & + \Delta\sum_{e} (S_e^z)^2 - \sum_{v}B_v\sum_{e\in K_v}S_e^z ,
\end{split}
\label{eq:H}
\end{equation}
where the second sum runs over the pairs of spins in $K_v$, $J>0$ and $J_\perp$ are the longitudinal and transverse exchange couplings, $\Delta$ is the single-ion anisotropy, and $B_v$ is a magnetic field acting on the cluster $K_v$. We consider the strongly anisotropic case $|J_\perp|\ll J$, in which the transverse coupling is only a weak perturbation. We take $B_v=(z_v-2)J$ and $\Delta=J+\mu$, so that the energy $\mu$ measures how far the anisotropy is from $J$. Since every spin belongs to two clusters, the Ising part of Eq.~\eqref{eq:H} can then be written, up to a constant, as
\begin{equation}
    H_0 = \frac{J}{2}\sum_{v}\left[m_v-(z_v-2)\right]^2 + \mu\sum_{e}(S_e^z)^2 ,
    \label{eq:H0}
\end{equation}
where $m_v=\sum_{e\in K_v}S^z_e$ is the magnetization of the cluster $K_v$. For $|\mu|\ll J$, the low-energy states therefore satisfy
\begin{equation}
m_v = z_v - 2 \quad \text{for every site } v ,
\label{eq:constraint}
\end{equation}
and every violation costs at least $J/2$. Since $S^z_e\in\{-1,0,1\}$, a cluster can satisfy this constraint in two ways: one spin is $-1$ and all others are $+1$, or two spins are $0$ and all others are $+1$. We draw a dimer on every bond with $S^z_e=-1$ and a loop segment on every bond with $S^z_e=0$, and leave the bonds with $S^z_e=+1$ empty. The low-energy states are then exactly the fully packed dimer-loop configurations of $\mathcal{G}$ (\figref{fig:model}).

All these states have the same value of the first term of Eq.~\eqref{eq:H0}. A configuration with $n_d$ dimers has $N-2n_d$ spins with $S^z_e=0$, so the single-ion term gives every dimer an energy $2\mu$. The transverse exchange $J_\perp$ connects different constrained states only at higher order in $J_\perp/J$, and at temperatures $T$ with $|J_\perp|\ll T\ll J$ it can be neglected. The low-temperature thermodynamics is then that of the classical partition function
\begin{equation}
    Z = \sum_{\mathcal{C}} e^{-2\beta\mu\, n_d(\mathcal{C})} = \sum_{\mathcal{C}} w^{n_d(\mathcal{C})},\qquad w = e^{-2\beta\mu},
    \label{eq:Z}
\end{equation}
which is Eq.~\eqref{eq:Z_intro}, with the inverse temperature $\beta=1/T$ in units where $k_B=1$.

On the Voronoi lattice every site has $z_v=3$, so every cluster is a triangle, and the spins form a random lattice of corner-sharing triangles, an amorphous counterpart of the kagome lattice. On the Delaunay lattice a cluster typically contains between $3$ and $10$ spins that all interact with one another. There the spin model is a formal construction rather than a model of a real magnet, while the dimer-loop model itself is well defined on any simple planar graph that admits a fully packed configuration.

\section{Monte Carlo Simulation}\label{sec:MC}
The constraint that every site is covered by a dimer or visited by a loop makes the model difficult to simulate with local updates, because changing the state of a single bond always violates it. We therefore use a worm algorithm~\cite{Prokofev2001,Syljuasen2002,Alet2005,Sandvik2006}, which passes from one allowed configuration to another through intermediate states with two defects. It is convenient to regard a dimer as two loop segments on the same bond, so that every site carries exactly two segments. An update begins at a randomly chosen site, where one segment is moved to an adjacent bond. One site is then left with a single segment, while another carries three. These two sites are the defects. The first, called the tail of the worm, stays in place, while the second, its head, moves through the lattice and rearranges dimers and loop segments along its path. When the head returns to the tail, the two defects annihilate and the configuration is fully packed again.

The fugacity enters through the choice of the path. At every move the head can continue to several sites, and each of them is chosen with a probability proportional to the weight $w^{n_d}$ of the resulting configuration. We use the version of the algorithm developed for the dimer-loop model in Ref.~\cite{Kundu2025}, together with the rule of Ref.~\cite{Pandey2026a} for lattices with odd cycles, such as the Delaunay and Voronoi lattices. It also applies when the coordination number varies from site to site. The individual moves are described in Supplementary Sec.~\ref{app:sim} and illustrated in \figref{fig:app_worm}. There we also show that the algorithm satisfies detailed balance and is ergodic, compare it with exact enumeration, and list the parameters of the simulations.

To generate a random lattice, we place $L^2$ points uniformly at random in a periodic square box of side $L$. Their Delaunay triangulation has $N=L^2$ sites, and its dual Voronoi lattice has $N=2L^2$ sites, so the Delaunay and Voronoi lattices of the same $L$ are built from the same number of points.

\section{Results}\label{sec:Results}
\subsection{Critical fugacity}\label{sec:wc}
To study the phase transition we follow the statistics of the loop sizes. In a given configuration, let $\ell_i$ be the lengths of the loops, where each dimer is counted as a loop of length $2$, and let $S_p=\sum_{i}\ell_i^p$ be the sum of their $p$-th powers. We use the quantity
\begin{equation}
    Q_2 = \left\langle \frac{S_2^2 - S_4}{S_2^2}\right\rangle = \left\langle \frac{\sum_{i\neq j}\ell_i^2\ell_j^2}{\big(\sum_i \ell_i^2\big)^2}\right\rangle,
    \label{eq:Q2}
\end{equation}
where $\langle\cdot\rangle$ is the Monte Carlo average. This quantity is a variant of the ratio of Refs.~\cite{Kundu2025,Pandey2026a}, in which the numerator and the denominator are averaged separately. $Q_2$ is small when a few long loops dominate $S_2$ and approaches $1$ when the system breaks up into many loops of comparable size, so it increases from the long-loop to the short-loop phase. Since we are working with random lattices, we study the disorder-averaged quantity $\llangle Q_2\rrangle$, averaged over many independent graphs for each linear size $L$. Like a Binder ratio~\cite{Binder1981}, $\llangle Q_2\rrangle$ is dimensionless and becomes independent of $L$ at the critical point, so the curves of $\llangle Q_2\rrangle$ versus $w$ for different sizes cross at the critical fugacity.

\begin{figure*}[t]
    \includegraphics[width=0.48\textwidth]{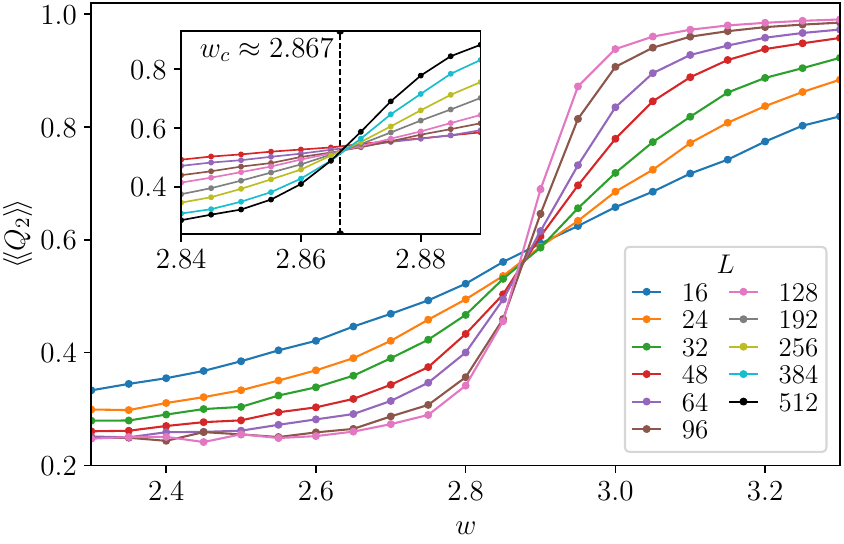}\hfill
    \includegraphics[width=0.48\textwidth]{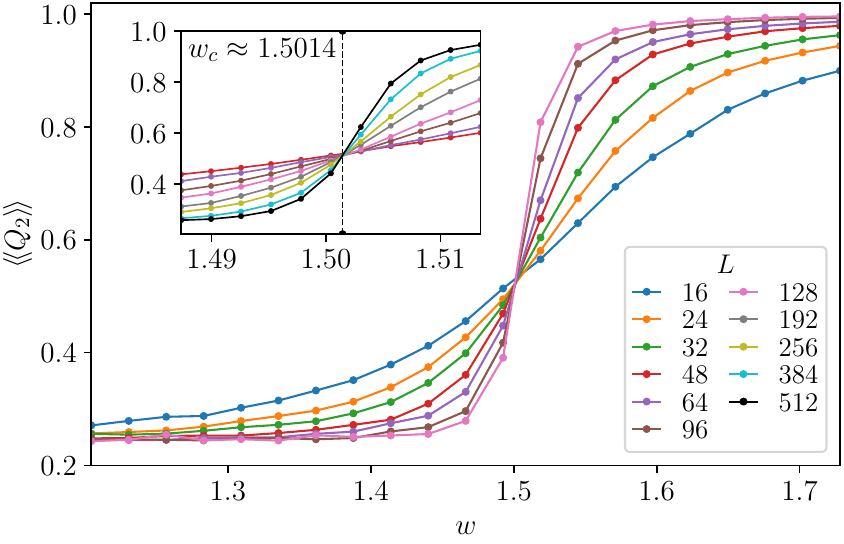}
    \caption{Disorder-averaged $\llangle Q_2\rrangle$ as a function of the dimer fugacity $w$ on the Delaunay (left) and on the Voronoi lattice (right), for linear sizes $L=16$--$128$ in the main panels and $L=48$--$512$ in the insets. The insets enlarge the region where the curves cross, and the dashed lines mark the mean of the crossings for the three largest pairs of neighboring sizes, $w_c\approx 2.867$ (Delaunay) and $w_c\approx 1.5014$ (Voronoi). Error bars are standard errors over the graphs and are mostly smaller than the symbols.}
    \label{fig:crossing}
\end{figure*}

\begin{figure}
    \centering
    \includegraphics[width=\linewidth]{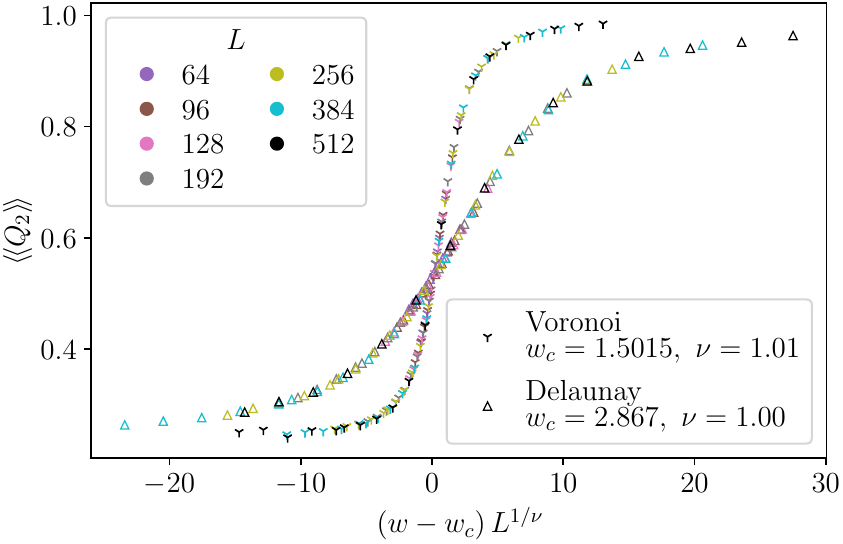}
    \caption{Scaling collapse of $\llangle Q_2\rrangle$ against $(w-w_c)L^{1/\nu}$ for the Voronoi lattice ($w_c=1.5015$, $\nu=1.01$) and the Delaunay lattice ($w_c=2.867$, $\nu=1.00$), for $L=64$--$512$, with the critical fugacity $w_c$ and the correlation-length exponent $\nu$ obtained from the collapse. Colors label the linear size $L$ as in \figref{fig:crossing}, and the two marker shapes distinguish the two lattices.}
    \label{fig:collapse}
\end{figure}

Both random lattices show such a crossing (\figref{fig:crossing}), and hence a transition between a long-loop and a short-loop phase. The curves cross at $w_c\approx 2.87$ on the Delaunay lattice and at $w_c\approx 1.50$ on the Voronoi lattice. On the Voronoi lattice this is very close to half the coordination number, $z/2=3/2$, whereas on the Delaunay lattice it lies clearly below half the mean coordination number, $\bar z/2=3$. The honeycomb lattice has the same coordination number as the Voronoi lattice but a slightly larger critical fugacity, $w_c=1.5321(3)$, so the coordination number alone does not fix $w_c$. The crossings still drift slightly downward with $L$ (Supplementary Sec.~\ref{app:fss}), so that on the Delaunay lattice they move away from $3$ as the size increases. When $w$ is rescaled with $w_c$ and the correlation-length exponent $\nu$, the curves for different sizes collapse onto a single curve (\figref{fig:collapse}). The best collapse is obtained for $\nu=1.00(2)$ on the Delaunay and $\nu=1.01(2)$ on the Voronoi lattice, both consistent with the Ising value $\nu=1$ found on the regular lattices.

\subsection{Critical exponents}\label{sec:exponents}
To identify the universality class, we measured four quantities at the critical point. The first is the slope of a dimensionless ratio similar to $\llangle Q_2\rrangle$, which grows as $L^{1/\nu}$. The second is the mean length of the largest loop, which grows as $L^{\theta_c}$, where $\theta_c$ is its fractal dimension. If the loops behave like domain walls of the critical Ising model, $\theta_c=11/8$~\cite{Beffara2008,Chelkak2014}, the value found on regular lattices~\cite{Kundu2025,Pandey2026a}. The third is the worm susceptibility $\chi$, the mean number of moves that a worm makes before it closes. It grows as $L^{2-\eta}$, where the anomalous dimension $\eta$ describes the decay of the correlations between the two defects of the worm and is $1/4$ for the Ising model, the value found on the triangular and kagome lattices~\cite{Pandey2026a}. The fourth is the fluctuation $C$ of the number of dimers per site, which plays the role of the specific heat.

The results are collected in Table~\ref{tab:exponents}. On both lattices $\theta_c$ and $2-\eta$ agree with the two-dimensional Ising values within their errors, which come mainly from the uncertainty of $w_c$, and $C$ grows logarithmically with $L$, as expected for the Ising specific-heat exponent $\alpha=0$~\cite{Onsager1944} (\figref{fig:app_fss}). The estimates of $1/\nu$ lie $1$--$4\%$ above the Ising value, which is more than their statistical errors, but they still change with $L$ and decrease toward $1$ for the largest sizes. The data collapse of \figref{fig:collapse} describes all sizes with a single $\nu$, and its error of $0.02$ is comparable to these deviations. We therefore regard the values of $1/\nu$ in Table~\ref{tab:exponents} as effective exponents that include corrections to scaling, and we find no sign of a universality class other than the Ising one. The details are given in Supplementary Sec.~\ref{app:fss}.

\begin{table}[t]
\caption{Critical properties of the dimer-loop model on random lattices, compared with the two-dimensional Ising values. $w_c$ is the critical fugacity, $\nu$ the correlation-length exponent, $\theta_c$ the fractal dimension of the largest loop, $\eta$ the anomalous dimension, and $C_1$ the coefficient of $\ln L$ in the fluctuation $C$ of the number of dimers, which is not universal. For $1/\nu$ we give the range of the estimates from different pairs of sizes. Supplementary Sec.~\ref{app:fss} describes how the values and their errors are obtained. $w_c$ is obtained from the data of Figs.~\ref{fig:crossing} and \ref{fig:collapse}, and the other values from a separate set of simulations with $1024$ graphs per size.}
\label{tab:exponents}
\begin{ruledtabular}
\begin{tabular}{@{}lccccc@{}}
Lattice & $w_c$ & $1/\nu$ & $\theta_c$ & $2-\eta$ & $C_1$ \\
\hline
Delaunay & $2.867(3)$ & $1.030$--$1.039$ & $1.37(3)$ & $1.73(2)$ & $0.131(5)$ \\
Voronoi & $1.5015(5)$ & $1.007$--$1.020$ & $1.37(2)$ & $1.74(1)$ & $0.230(4)$ \\
2D Ising & -- & $1$ & $11/8$ & $7/4$ & -- \\
\end{tabular}
\end{ruledtabular}
\end{table}

\subsection{Disorder and the Harris criterion}\label{sec:harris}
\begin{figure*}[t]
    \includegraphics[width=0.48\textwidth]{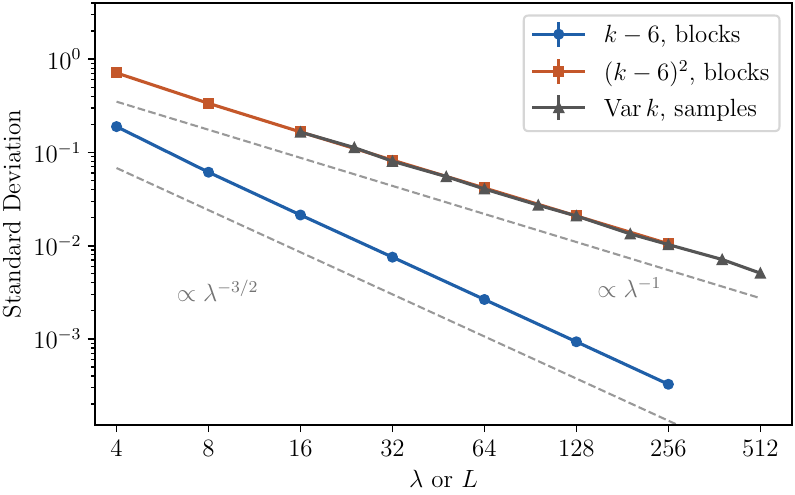}\hfill
    \includegraphics[width=0.48\textwidth]{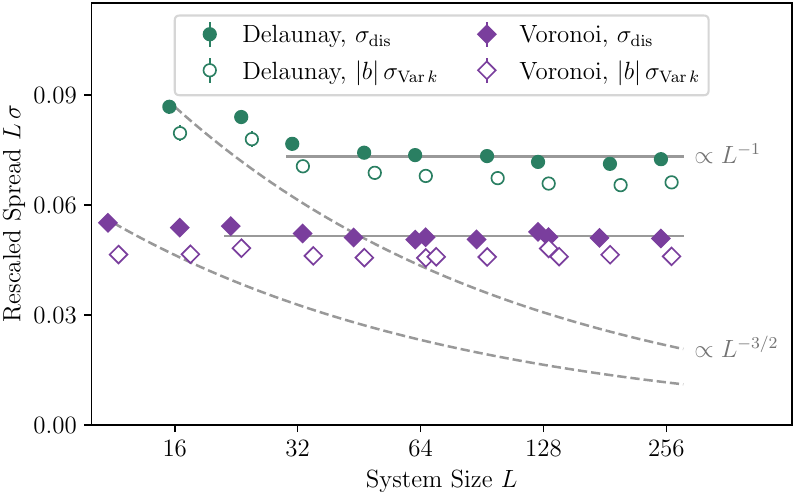}
    \caption{Disorder fluctuations of the random lattices, where $k$ is the number of sides of a Voronoi face. Left: standard deviation of the averages of $k-6$ and $(k-6)^2$ over square blocks of side $\lambda$, and of the variance of $k$ in whole samples of linear size $L$. The dashed lines have slopes $-3/2$ and $-1$, and the error bars are smaller than the symbols. Right: spread $\sigma$ of $\ln w_{c,g}$ over graphs, multiplied by $L$, where $w_{c,g}$ is the critical fugacity of the graph $g$. Filled symbols show the full spread $\sigma_{\rm dis}$, and open symbols the part $|b|\,\sigma_{\mathrm{Var}\,k}$ that follows the variance of $k$ (Supplementary Sec.~\ref{app:disorder}). The solid lines are fits of $\sigma\propto L^{-1}$ for $N\geq1024$, and the dashed curves show $\sigma\propto L^{-3/2}$, drawn from the value at the smallest size. Symbols are shifted slightly along $L$ for clarity.}
    \label{fig:disorder}
\end{figure*}

We now ask which kind of disorder controls the transition. The left panel of \figref{fig:disorder} shows that the random lattices contain two kinds. Here $k$ is the number of sides of a Voronoi face, which by duality equals the coordination number $z_v$ of the corresponding Delaunay site. We use a separate symbol because every site of the Voronoi lattice itself has $z_v=3$. The average of $k-6$ over a block of side $\lambda$ fluctuates as $\lambda^{-3/2}$, which is the Barghathi--Vojta law~\cite{Barghathi2014}. The average of $(k-6)^2$, which measures the local spread of $k$, is not constrained by Euler's relation, and it fluctuates as $\lambda^{-1}$, as for uncorrelated disorder.

Harris's argument compares the shift of the critical point caused by the disorder in a system of linear size $L$ with the width of the critical region, which shrinks as $L^{-1/\nu}$. The disorder is irrelevant if the shift shrinks faster~\cite{Harris1974,Aharony1996,Wiseman1998}. In a simulation this shift can be measured directly, because each random graph $g$ has its own critical fugacity $w_{c,g}$, and these values scatter from graph to graph around $w_c$. We determined $w_{c,g}$ for $1024$ graphs of each size, and we denote by $\sigma_{\rm dis}$ the standard deviation of $\ln w_{c,g}$ over the graphs, free of the statistical error of the simulation (Supplementary Sec.~\ref{app:disorder}). The right panel of \figref{fig:disorder} shows $L\sigma_{\rm dis}$, which is constant if $\sigma_{\rm dis}\propto L^{-1}$. Apart from the smallest sizes it stays flat on both lattices. The spread therefore decreases as $L^{-1}$, as for uncorrelated disorder. In a whole periodic sample Euler's relation fixes the mean of $k$ to exactly $6$, so this spread must come from other properties of the lattice. In a region of a larger lattice the mean of $k$ also fluctuates, but its contribution decreases faster, as $\lambda^{-3/2}$, and becomes negligible at large scales.

\begin{figure*}[t]
    \centering
    \includegraphics[width=0.48\textwidth]{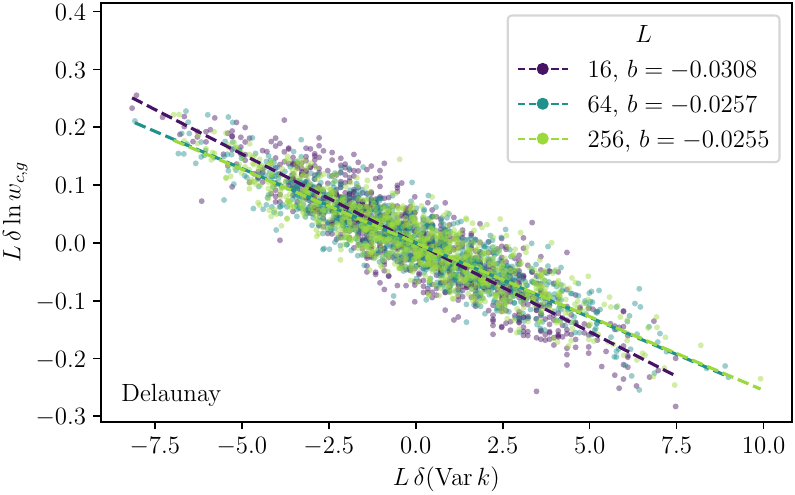}
    \hfill
    \includegraphics[width=0.48\textwidth]{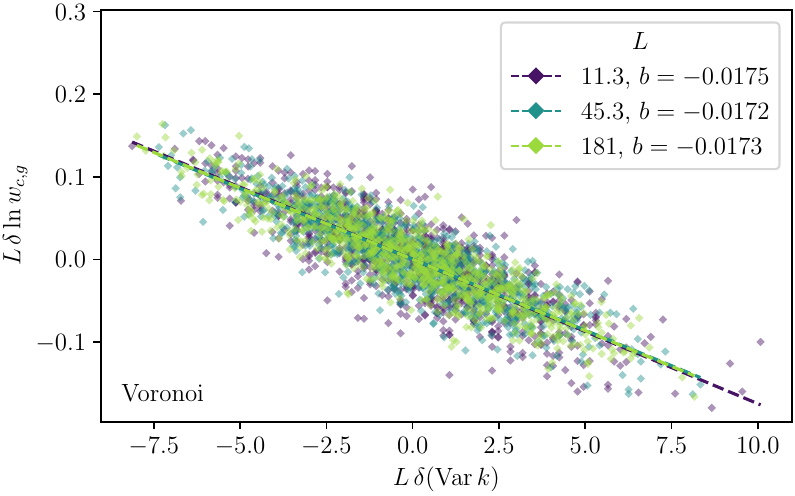}
    \caption{Critical fugacity $w_{c,g}$ of individual graphs $g$ against the variance of $k$ in each graph, for the Delaunay (left) and Voronoi (right) lattices, with $N=256$, $4096$ and $65\,536$ sites and $1024$ graphs per size. $\delta$ denotes the deviation from the mean over all graphs of the same size, and both axes are multiplied by the linear size $L$. The dashed lines are least-squares fits with the slopes $b$ given in the legends. Each point is the average of two independent runs, with a statistical error of about a fifth of $\sigma_{\rm dis}$.}
    \label{fig:corr}
\end{figure*}

The origin of this spread can also be identified. The critical fugacity of a graph is strongly correlated with the variance of $k$ in the same graph (\figref{fig:corr}), and graphs with a broader distribution of $k$ have a lower critical fugacity. This single number accounts for more than $80\%$ of $\sigma_{\rm dis}^2$ on the Delaunay lattice and for more than $70\%$ on the Voronoi lattice. This shows that the spread is controlled by the uncorrelated part of the lattice fluctuations, which decays with the exponent $a=d/2=1$, and not by the anticorrelated part, for which $a=3/2$. With $a=d/2$ the generalized criterion $a\nu>1$ reduces to the original Harris criterion $d\nu>2$, which is marginal at $\nu=1$.

The effect of the disorder on the transition is also weak. We define the width of the critical region as the change of $\ln w$ over which the dimensionless ratio used for $1/\nu$ changes by $1$ at its slope at the transition. At every size $\sigma_{\rm dis}$ is only about $1\%$ of this width, and this ratio does not grow with $L$, as expected for marginal disorder. At a fixed $w$ close to $w_c$, the mean length of the largest loop and $\chi$ differ between graphs by only about $2$--$3\%$ (Supplementary Sec.~\ref{app:disorder}). At $\nu=1$ the $L^{-1}$ law of the spread coincides with the $L^{-1/\nu}$ law expected at a random fixed point~\cite{Aharony1996,Wiseman1998}, so the spread alone cannot tell a clean from a random fixed point, but the exponents in Table~\ref{tab:exponents} give no sign of a different fixed point. Since $w$ is the parameter that tunes the transition, a random local shift of the critical fugacity acts like a random local temperature. If, as we assume, the lattice disorder does not couple to the Ising order parameter, then in the Ising effective theory~\cite{Pandey2026b} it couples to the energy operator, as random bonds do in the random-bond Ising model, where such disorder is marginally irrelevant~\cite{Dotsenko1983,Shankar1987,Ludwig1987}. We therefore expect departures from clean Ising behavior to appear only through logarithmic corrections, which cannot be resolved at the sizes studied here.

\subsection{Archimedean lattices}\label{sec:arch}
We now return to the relation $w_c\approx z/2$ and test it on the seven Archimedean lattices~\cite{Grunbaum1987} other than the square, honeycomb, triangular and kagome lattices. On the truncated hexagonal lattice, also known as the star lattice, the limit $w\to\infty$ is the dimer model of Ref.~\cite{Fjaerestad2008}. The critical fugacities are given in Table~\ref{tab:archimedean}, and the crossings from which they are obtained are shown in Supplementary Sec.~\ref{app:arch}. On the snub square lattice $w_c$ lies only $0.3\%$ below $z/2$, and on the four other lattices that contain triangles it lies $3$--$12\%$ below $z/2$. The two bipartite lattices among these seven behave differently. On the truncated square lattice the transition occurs far below $z/2$, and its critical exponents cannot be determined at the sizes studied here (Supplementary Sec.~\ref{app:arch}). On the truncated trihexagonal lattice we find no transition at all. There $Q_2$ increases with $L$ at every $w$ studied and approaches $1$, so the system stays in the short-loop phase. A possible reason is given in Supplementary Sec.~\ref{app:arch}. The relation $w_c\approx z/2$ is therefore not a general property of the model, even in two dimensions.

\begin{table}[t]
\caption[Critical fugacities on Archimedean lattices]{Critical fugacities on Archimedean lattices, labeled by their vertex configurations (``Vertices''), where $z$ is the coordination number. Except for the truncated square lattice, the errors are statistical and do not include a possible remaining drift with $L$ (Supplementary Sec.~\ref{app:arch}).}
\label{tab:archimedean}
\begin{ruledtabular}
\begin{tabular}{@{}lcccc@{}}
Lattice & Vertices & $z$ & $w_c$ & $w_c/(z/2)$ \\
\hline
Snub square & $3^2.4.3.4$ & $5$ & $2.4935(8)$ & $0.997$ \\
Elongated triangular & $3^3.4^2$ & $5$ & $2.4266(8)$ & $0.971$ \\
Rhombitrihexagonal & $3.4.6.4$ & $4$ & $1.9030(3)$ & $0.952$ \\
Snub hexagonal & $3^4.6$ & $5$ & $2.2949(8)$ & $0.918$ \\
Truncated hexagonal & $3.12^2$ & $3$ & $1.3144(4)$ & $0.876$ \\
Truncated square & $4.8^2$ & $3$ & $0.58(1)$ & $0.39(1)$ \\
Truncated trihexagonal & $4.6.12$ & $3$ & -- & -- \\
\end{tabular}
\end{ruledtabular}
\end{table}

\section{Conclusion}\label{sec:Conclusion}
We have studied the fully packed dimer-loop model on two random planar lattices, periodic Poisson--Delaunay triangulations and their dual Voronoi lattices. Both host the loop-proliferation transition, with critical exponents within a few percent of the two-dimensional Ising values. On the Voronoi lattice the critical fugacity is very close to half the coordination number. On the Delaunay lattice it lies below half the mean coordination number, $\bar z/2=3$, and the finite-size crossings drift away from $3$ as the linear size $L$ increases. The relation $w_c\approx z/2$ therefore holds approximately, but $w_c$ on a lattice with varying coordination is not set by the mean coordination number alone. To our knowledge there is no analytical argument for why $w_c\approx z/2$ holds on so many lattices. It also fails on some regular lattices: $w_c=0.58(1)$ on the truncated square lattice, and the truncated trihexagonal lattice has no transition for dimer fugacities $0.05\leq w\leq 4.4$, the whole range studied.

On the side of disorder, the topological randomness of these lattices is not purely of the anticorrelated Barghathi--Vojta type as far as the transition is concerned. The critical fugacity of an individual graph is strongly correlated with the variance of $k$, the number of sides of a Voronoi face or the coordination number of the corresponding Delaunay site, which Euler's relation does not constrain and which accounts for most of the graph-to-graph spread. This spread decreases as $L^{-1}$. The relevant stability criterion is therefore the original Harris criterion, which is marginal for the Ising correlation-length exponent $\nu=1$. The effect of the disorder on the transition is weak, since the spread is only about $1\%$ of the width of the critical region at all sizes studied, and we expect the disorder to be marginally irrelevant, as in the random-bond Ising model. Testing this expectation, for example by looking for logarithmic corrections, requires much larger lattices or stronger disorder. A natural next step is therefore to study the model on diluted regular lattices, in particular on the triangular lattice, where the disorder is uncorrelated and its strength can be tuned through the density of vacancies.

\noindent
\begin{acknowledgments}
I thank Karnpriya Pandey for fruitful discussions. I acknowledge support from the Ministry of Education, Government of India, through the Prime Minister's Research Fellowship (PMRF). The computational resources were funded by an Anusandhan National Research Foundation (ANRF) Core Research Grant (CRG). Claude Code (Anthropic, Claude Sonnet 5.5 and Claude Opus 5.6) and Claude (Anthropic, Claude Opus 5.5) were used to assist with writing code, preparing figures, and drafting and editing the manuscript.
\end{acknowledgments}

\section*{Data and Code Availability}
A Monte Carlo code for the simulations described in this paper, the input files for the lattices and system sizes studied here, and the data and codes used to make the figures and tables are available at \url{https://github.com/hiranglyphs/DimerLoopRandLat}. The full time series of the simulations are available from the author upon reasonable request.
\par\vspace{0pt plus 1fill}

\bibliography{ref}
\onecolumngrid
\clearpage
\setcounter{section}{0}
\setcounter{figure}{0}
\setcounter{table}{0}
\setcounter{equation}{0}
\renewcommand{\thesection}{S\arabic{section}}
\renewcommand{\thefigure}{S\arabic{figure}}
\renewcommand{\thetable}{S\arabic{table}}
\renewcommand{\theequation}{S\arabic{equation}}
\renewcommand{\theHsection}{S\arabic{section}}
\renewcommand{\theHfigure}{S\arabic{figure}}
\renewcommand{\theHtable}{S\arabic{table}}
\renewcommand{\theHequation}{S\arabic{equation}}
\begin{center}
\textbf{\large Supplementary Material for\\[2pt] ``Phase Transition in the Fully Packed Dimer-Loop Model on Random Lattices''}
\end{center}
\vspace{8pt}
\twocolumngrid

In this Supplementary Material we give the details behind the results of the main text. We first describe how the random lattices are built and how strongly they fluctuate (Sec.~\ref{app:lattices}). We then describe the worm algorithm, show that it satisfies detailed balance and is ergodic on these lattices, test it against exact enumeration, and list the parameters of the simulations (Sec.~\ref{app:sim}). The finite-size scaling analysis that leads to $w_c$ and the critical exponents is presented in Sec.~\ref{app:fss}, and the critical fugacities of individual graphs, on which our discussion of the Harris criterion rests, are analyzed in Sec.~\ref{app:disorder}. Finally, Sec.~\ref{app:arch} contains the results for the Archimedean lattices.

\section{Random lattices}\label{app:lattices}
\subsection{Construction}
We place $L^2$ points independently and uniformly at random in a periodic square box of side $L$, so that the density of points is $1$. Two points are joined by a bond of the Delaunay lattice if their Voronoi cells share an edge. To obtain the periodic triangulation we surround the box with periodic copies of the points, triangulate all of them, and keep one copy of each triangle. The margin of copies is wider than the diameter of the largest circle that passes through the corners of a triangle and contains no point, so the copies left out cannot change the result. The sites of the Voronoi lattice are the centers of these circles, one for each triangle, and two of them are joined by a bond if their triangles share an edge.

On a torus, Euler's relation requires that $L^2$ points give exactly $2L^2$ triangles and $3L^2$ bonds, so the mean of $k$ is exactly $6$. A graph in which a site is joined to itself, or to another site by more than one bond, would be redrawn, and so would a graph that has no fully packed dimer-loop configuration. Not one of the graphs used for the critical exponents and the disorder fluctuations had to be redrawn.

\subsection{Fluctuations of the coordination number}
The left panel of \figref{fig:disorder} compares two kinds of fluctuations of the lattice. To measure them we divide a periodic sample into square blocks of side $\lambda$ and average $k-6$ and $(k-6)^2$ over the points in each block. We used $64$ samples of $1024^2$ points and $\lambda=4$ to $256$. For $\lambda\geq16$ the standard deviations of the block averages follow
\begin{equation}
    \sigma\big[\,\overline{k-6}\,\big]\propto \lambda^{-1.505(3)},\;\;
    \sigma\big[\,\overline{(k-6)^2}\,\big]\propto \lambda^{-0.999(3)},
    \label{eq:blocks}
\end{equation}
where the bar denotes the average over a block. The first exponent agrees with the value $3/2$ predicted by Barghathi and Vojta~\cite{Barghathi2014}, and the second with $d/2=1$, the value for uncorrelated disorder. If blocks with $\lambda=8$ are included, the exponents become $1.515(2)$ and $1.010(1)$, but $\chi^2$ rises from $0.3$ and $2.0$ for $3$ degrees of freedom to $14.6$ and $26.7$ for $4$ degrees of freedom, which shows that corrections at small $\lambda$ are still visible there.

For the critical fugacity of a whole graph the relevant quantity is the variance of $k$ in that graph, $\mathrm{Var}\,k$. We measured it in $4000$ samples for each of the sizes $L=16$, $24$, $32$, $48$, $64$, $96$ and $128$, and in $1600$ samples for each of the sizes $L=192$, $256$, $384$ and $512$. Its mean is $1.781$ and does not depend on $L$ within the errors, while its standard deviation over samples decays as $L^{-1.001(4)}$. The variance of $k$ thus behaves like the average of an uncorrelated random variable over the $L^2$ points of the sample.

\section{Monte Carlo simulation}\label{app:sim}
\subsection{The worm update}
\begin{figure*}[t]
    \centering
    \includegraphics[width=0.98\textwidth]{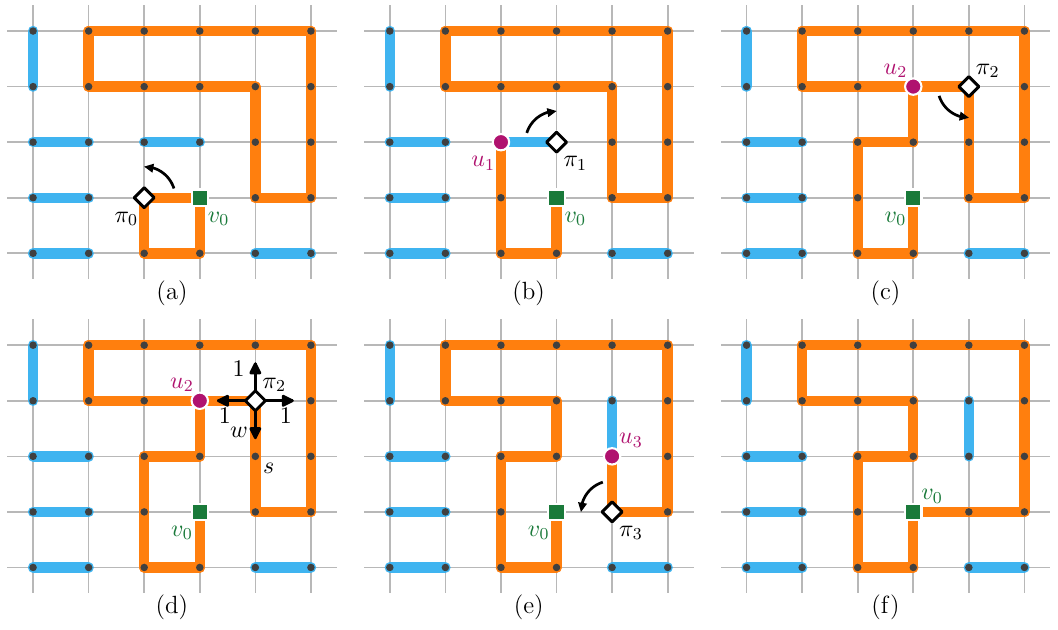}
    \caption{A worm update on a part of the square lattice, with dimers in sky blue and loop segments in orange. The green square is the tail $v_0$, the circle the head $u_n$ after $n$ moves, and the open diamond the pivot $\pi_n$ of the next move. The curved arrows show how a segment is moved about the pivot. (a) Initial configuration. (b) After the first move the tail has one segment and the head $u_1$ has three. Two of them form a dimer, whose other end is the next pivot. (c) The second move has broken this dimer. (d) The same state as in (c), with the four possible positions of the head after the next move and their relative weights. The weight is $w$ for the site $s$, where a dimer is created, and $1$ for the other three, so the probabilities are $w/(w+3)$ and $1/(w+3)$. (e) The state after $s$ has been chosen. (f) In the fourth move the head reaches the tail, and a new fully packed configuration is obtained. The two loops of (a) have merged into one, one dimer has been broken and another one created.}
    \label{fig:app_worm}
\end{figure*}

We regard each dimer as two loop segments on the same bond, so that every site of $\mathcal{G}$ carries exactly two segments in a fully packed configuration. An update moves these segments one at a time, as shown for the square lattice in \figref{fig:app_worm}. It consists of the following steps.
\begin{enumerate}
    \item \textbf{Start.} A site $v_0$ is chosen uniformly at random. It is the tail of the worm and also the first position of its head. If $v_0$ is visited by a loop, one of its two neighbors along the loop is chosen with probability $1/2$ as the first pivot $\pi_0$. If $v_0$ carries a dimer, the worm is started only with probability $1/2$, and $\pi_0$ is the site at the other end of the dimer.
    \item \textbf{Move.} Let the head be at the site $u$ and the pivot be $\pi$. One segment is taken from the bond $(u,\pi)$ and put on the bond $(\pi,u')$, where $u'$ is one of the $z_\pi$ neighbors of $\pi$, including $u$ itself. The pivot holds a second segment, which does not move. If $s$ denotes the other end of the bond on which this second segment lies, $u'=s$ is chosen with probability $w/(w+z_\pi-1)$ and each of the other neighbors with probability $1/(w+z_\pi-1)$. The choice $u'=s$ puts both segments of the pivot on the same bond, which then carries a dimer. The site $u'$ is the new position of the head.
    \item \textbf{End or next pivot.} If $u'=v_0$, the defects annihilate and the update is complete. Otherwise the head carries three segments, one of which has just arrived through $\pi$. If two of the three form a dimer, the next pivot is fixed. It is the other end of the dimer if the dimer does not lead to $\pi$, and otherwise the other end of the bond with the third segment. If the three segments lie on different bonds, the next pivot is chosen with probability $1/2$ from the ends of the two bonds that do not lead to $\pi$. The update then continues with step 2.
\end{enumerate}
On a bipartite lattice the tail and all positions of the head lie on one sublattice and the pivots on the other, so the tail can never become a pivot. On a graph with odd cycles it can, and we then follow Ref.~\cite{Pandey2026a}. The tail holds only one segment, the one on $(u,v_0)$, and this segment is moved with equal probability to any of the $z_{v_0}$ bonds at $v_0$. The new position $u'$ differs from $v_0$, so the update continues until the head reaches $v_0$ in a later move.

\subsection{Detailed balance}
We now show that the update satisfies detailed balance on any graph that has a fully packed configuration, including graphs with odd cycles and varying coordination numbers. The equilibrium probability of a fully packed configuration is $P_{\rm eq}(\mathcal{C})\propto w^{n_d(\mathcal{C})}$, and the probabilities $\Gamma$ of the updates that connect two configurations $\mathcal{C}_1$ and $\mathcal{C}_2$ have to satisfy
\begin{equation}
    P_{\rm eq}(\mathcal{C}_1)\,\Gamma_{\mathcal{C}_1\rightarrow \mathcal{C}_2} = P_{\rm eq}(\mathcal{C}_2)\,\Gamma_{\mathcal{C}_2\rightarrow \mathcal{C}_1}.
    \label{eq:db}
\end{equation}
Let a bond with two segments be a dimer, also in the intermediate configurations, and let $W=w^{n_d}$ be the weight of any such configuration.

Consider one move of the head from $u$ to $u'$ about the pivot $\pi$. Only the bonds $(u,\pi)$ and $(\pi,u')$ change, and after the move the pivot carries a dimer only if $u'=s$. The new configuration therefore has a weight proportional to $w$ for $u'=s$ and to $1$ otherwise, and the probability of choosing $u'$ given above is
\begin{equation}
    P(u\to u')=\frac{W_{u'}}{\sum_{u''}W_{u''}}=\frac{w^{\delta_{u',s}}}{w+z_\pi-1},
    \label{eq:exit}
\end{equation}
where $W_{u'}$ is the weight of the configuration with the head at $u'$, and the sum runs over the neighbors $u''$ of $\pi$. The denominator depends only on the pivot, which is the same for the move $u\to u'$ and for its reverse $u'\to u$. It cancels in the ratio of the two, whatever the coordination number of $\pi$, and
\begin{equation}
    \frac{P(u\to u')}{P(u'\to u)}=\frac{W_{u'}}{W_u}.
    \label{eq:local}
\end{equation}

The choice of the next pivot preserves this relation. If the three segments of the head lie on different bonds, each of the two bonds that do not lead to $\pi$ is chosen with probability $1/2$, and the reverse worm, which arrives through the new pivot, chooses $\pi$ with the same probability. If two of the segments form a dimer, there is only one possible new pivot, both for the worm and for its reverse. At the start of the worm a tail visited by a loop has two possible pivots, each chosen with probability $1/2$, whereas a tail carrying a dimer has only one. The worm is started from a dimer with probability $1/2$ in order to give every first pivot the same probability, since the reverse worm may have to start from a loop where the original one started from a dimer.

If the pivot is the tail $v_0$ itself, no bond at $v_0$ is a dimer before or after the move, because the tail holds a single segment. All exits lead to the same weight, so that choosing among the $z_{v_0}$ neighbors with equal probability satisfies \eqnref{eq:local}. Multiplying \eqnref{eq:local} over all moves of a worm that leads from $\mathcal{C}_1$ to $\mathcal{C}_2$, we find that the probabilities of this worm and of its reverse have the ratio $w^{n_d(\mathcal{C}_2)-n_d(\mathcal{C}_1)}$. This holds for every worm that connects the two configurations, and the sum over all of them gives \eqnref{eq:db}.

\subsection{Ergodicity}
The algorithm is also ergodic for every $w>0$ on any graph that has a fully packed configuration. To show this, we construct a sequence of worms that leads from a configuration $\mathcal{C}_1$ to any other configuration $\mathcal{C}_2$. Let $x_e=0$, $1$ or $2$ be the number of segments on the bond $e$ in the current configuration and $x'_e$ the number in $\mathcal{C}_2$. We call a bond with $x_e>x'_e$ a surplus bond and a bond with $x_e<x'_e$ a deficit bond. Every site carries two segments in both configurations, so the surplus and the deficit of the bonds at a site add up to the same number.

We start a worm at a site $v_0$ that has a surplus bond, and choose the other end of this bond as the first pivot. The move takes one segment from the surplus bond, and since the surplus and the deficit at the pivot were equal, the pivot has a deficit bond on which the segment can be put. The head now has one segment more than in $\mathcal{C}_2$, so it has a surplus bond, through which the worm continues in the same way. This bond is not the one through which the head arrived, because that bond had a deficit before the segment was added to it. If the head carries a dimer on another bond, the surplus bond is this dimer, since the only other segment at the head has just arrived. The surplus bond is therefore always one of the choices that the algorithm allows for the next pivot, and all exits from a pivot have a nonzero probability for $w>0$. The same is true if the pivot is the tail.

Every move reduces $\sum_e|x_e-x'_e|$ by two, so the worm must end, and it can end only at $v_0$. If the configuration then still differs from $\mathcal{C}_2$, we start another worm in the same way. After a finite number of worms the sum is zero and $\mathcal{C}_2$ is reached. The graph does not have to be bipartite, and it does not even have to be connected, because the tail of a worm is chosen among all sites. At $w=0$ the argument fails, since a move that creates a dimer then has zero probability.

\subsection{Initial configuration and test against exact results}
Every run starts from a fully packed configuration obtained from a perfect matching of $\mathcal{G}$ or of its bipartite double cover, and the equilibration described below removes the dependence on this choice.

We have tested the algorithm on two small non-bipartite graphs on which all configurations can be enumerated, the Petersen graph and a ten-site triangulation of the torus. The Petersen graph is not planar, but the algorithm and the proofs above do not require planarity. Table~\ref{tab:exact} shows that the simulated averages of $n_d$, $n_d^2$ and $S_2$ agree with the exact values, with relative errors below $10^{-4}$.

\begin{table}[t]
\caption{Test of the worm algorithm against exact enumeration on the Petersen graph and on a ten-site triangulation of the torus. The numbers in brackets are the statistical errors of the last digits.}
\label{tab:exact}
\begin{ruledtabular}
\begin{tabular}{@{}lcccc@{}}
Graph & $w$ & Observable & Exact & Monte Carlo \\
\hline
Petersen & $2$ & $\langle n_d\rangle$ & $4.34211$ & $4.34206(13)$ \\
 &  & $\langle n_d^2\rangle$ & $21.18421$ & $21.18400(75)$ \\
 &  & $\langle S_2\rangle$ & $27.10526$ & $27.10540(141)$ \\
Torus & $2$ & $\langle n_d\rangle$ & $3.50840$ & $3.50826(16)$ \\
 &  & $\langle n_d^2\rangle$ & $15.07339$ & $15.07254(101)$ \\
 &  & $\langle S_2\rangle$ & $31.38992$ & $31.39158(151)$ \\
Torus & $3$ & $\langle n_d\rangle$ & $4.37327$ & $4.37333(11)$ \\
 &  & $\langle n_d^2\rangle$ & $20.59318$ & $20.59363(78)$ \\
 &  & $\langle S_2\rangle$ & $24.08431$ & $24.08358(85)$ \\
\end{tabular}
\end{ruledtabular}
\end{table}

\subsection{Simulation parameters}
We performed two sets of simulations on the random lattices. The first covers a range of dimer fugacities and is used for the crossings and the data collapse in Figs.~\ref{fig:crossing} and \ref{fig:collapse}. The two lattices are studied at the same sizes and at the same values of $w$ relative to $w_c$. For each size we combine a wide scan with a second scan close to the crossing, as listed in Table~\ref{tab:set1}. We give the lengths of these runs in numbers of worms. For the wide scan of the Delaunay lattice with $L\geq24$ we discard the first $15\tau_{S_2}$ worms and then measure every $2.5\tau_{S_2}$ worms, where $\tau_{S_2}$ is the integrated autocorrelation time of $S_2$, measured for each $L$ and $w$ in separate runs on two graphs. All other runs, including those of the wide scan below the crossing for $L=192$, $256$ and $384$, have the fixed lengths given in Table~\ref{tab:set1runs}. The error bars are standard errors over the graphs, so they contain both the statistical error of the simulation and the disorder fluctuations.

\begin{table}[t]
\caption{First set of simulations, used for Figs.~\ref{fig:crossing} and \ref{fig:collapse} and for $w_c$ in Table~\ref{tab:exponents}. The range of $w$ is given relative to $w_c$ and is the same for both lattices. $R$ is the number of graphs, where two numbers refer to the Delaunay and the Voronoi lattice, and the last column is the number of measurements per graph at each $w$. For $L\geq192$ the wide scan is used only below and above the range of the second scan. For $L=512$ the part below it is given for the Voronoi lattice only, because the corresponding Delaunay runs were too short to reach equilibrium and are not used.}
\label{tab:set1}
\begin{ruledtabular}
\begin{tabular}{@{}lcccc@{}}
$L$ & $w/w_c$ & Points & $R$ & Meas. \\
\hline
$16$ & $0.80$--$1.15$ & $21$ & $32$ & $400$ \\
$24$, $32$, $48$ & $0.80$--$1.15$ & $21$ & $16$, $32$ & $400$ \\
$64$ & $0.80$--$1.15$ & $21$ & $12$, $32$ & $400$ \\
$96$ & $0.80$--$1.15$ & $21$ & $8$, $24$ & $400$ \\
$128$ & $0.80$--$1.15$ & $21$ & $8$, $16$ & $400$ \\
$192$, $256$ & $0.98$--$0.99$ & $6$ & $32$ & $1200$ \\
$384$ & $0.98$--$0.99$ & $6$ & $24$ & $1200$ \\
$512$ & $0.98$--$0.99$ & $6$ & --, $4$ & $300$ \\
$192$, $256$ & $1.01$--$1.03$ & $8$ & $8$ & $300$ \\
$384$ & $1.01$--$1.03$ & $8$ & $6$ & $300$ \\
$512$ & $1.01$--$1.03$ & $8$ & $4$ & $300$ \\
\hline
$48$ & $0.99$--$1.01$ & $11$ & $64$ & $1200$ \\
$64$ & $0.99$--$1.01$ & $11$ & $32$, $64$ & $1200$ \\
$96$ & $0.99$--$1.01$ & $11$ & $32$, $48$ & $1200$ \\
$128$, $192$, $256$ & $0.99$--$1.01$ & $11$ & $32$ & $1200$ \\
$384$ & $0.99$--$1.01$ & $11$ & $24$ & $1200$ \\
$512$ & $0.99$--$1.01$ & $11$ & $16$ & $1200$ \\
\end{tabular}
\end{ruledtabular}
\end{table}

\begin{table}[t]
\caption{Equilibration of the first set of simulations and separation of successive measurements, both in numbers of worms. In the wide scan of the Delaunay lattice with $L\geq24$ the equilibration is $15\tau_{S_2}$ and the separation $2.5\tau_{S_2}$ instead, except below the crossing for $L=192$, $256$ and $384$, where the values of the table apply. The Voronoi values apply to all scans.}
\label{tab:set1runs}
\begin{ruledtabular}
\begin{tabular}{@{}ccccc@{}}
 & \multicolumn{2}{c}{Delaunay} & \multicolumn{2}{c}{Voronoi} \\
$L$ & Equil. & Separation & Equil. & Separation \\
\hline
$16$ & $372$ & $19$ & $688$ & $34$ \\
$24$ & -- & -- & $910$ & $46$ \\
$32$ & -- & -- & $1110$ & $56$ \\
$48$ & $794$ & $40$ & $1468$ & $73$ \\
$64$ & $1000$ & $40$ & $1850$ & $74$ \\
$96$ & $1500$ & $50$ & $2775$ & $92$ \\
$128$ & $2000$ & $70$ & $3700$ & $130$ \\
$192$ & $3000$ & $115$ & $5000$ & $200$ \\
$256$ & $3500$ & $125$ & $8000$ & $300$ \\
$384$ & $4000$ & $160$ & $15\,000$ & $500$ \\
$512$ & $5000$ & $200$ & $20\,000$ & $650$ \\
\end{tabular}
\end{ruledtabular}
\end{table}

The second set is used for the critical exponents and for the disorder fluctuations, which require many more graphs. Here we simulated $1024$ random graphs of each of nine sizes, with the same numbers of sites $N$ on both lattices. A Voronoi graph with $N$ sites is built from $N/2$ points, so its linear size is $L=\sqrt{N/2}$. To compare the two lattices also at equal linear size, we added Voronoi graphs with $L=64$, $128$ and $256$. Each graph was simulated twice, independently, at a single fugacity $w_0$ close to $w_c$. The parameters are given in Table~\ref{tab:set2}. One sweep consists of $N_{\rm worm}=N^{1/8}$ worms, rounded to the nearest integer, and each run has $10^4$ sweeps of equilibration. The integrated autocorrelation time $\tau_{n_d}$ of $n_d$ grows with $N$ at fixed $N_{\rm worm}$ but stays below $23$ sweeps in every run, so that the equilibration is more than $400$ times longer. As a further check we compared the averages of $n_d$ and $S_2$ in the first and the second half of each run. Over all runs, the difference of the two halves divided by its statistical error has a mean of $-0.005(5)$ and a standard deviation of $1.01$ on both lattices, as expected for runs in equilibrium.

\begin{table*}[t]
\caption{Second set of simulations, with $1024$ graphs per size and two independent runs per graph, used for the exponents in Table~\ref{tab:exponents} and for Figs.~\ref{fig:disorder}, \ref{fig:corr}, \ref{fig:app_fss} and \ref{fig:app_disorder}. $N$ is the number of sites, $N_{\rm worm}$ the number of worms per sweep, $L$ the linear size, $w_0$ the fugacity of the simulation, $M$ the number of measurements per run, one after every sweep, and $\tau_{n_d}$ the mean integrated autocorrelation time of $n_d$ in sweeps.}
\label{tab:set2}
\begin{ruledtabular}
\begin{tabular}{@{}cccccccccc@{}}
 & & \multicolumn{4}{c}{Delaunay} & \multicolumn{4}{c}{Voronoi} \\
$N$ & $N_{\rm worm}$ & $L$ & $w_0$ & $M/10^3$ & $\tau_{n_d}$ & $L$ & $w_0$ & $M/10^3$ & $\tau_{n_d}$ \\
\hline
$256$ & $2$ & $16$ & $2.8503$ & $90$ & $3.1$ & $11.3$ & $1.5044$ & $90$ & $4.9$ \\
$576$ & $2$ & $24$ & $2.8695$ & $110$ & $4.1$ & $17.0$ & $1.5032$ & $110$ & $6.3$ \\
$1024$ & $2$ & $32$ & $2.8709$ & $120$ & $5.0$ & $22.6$ & $1.5016$ & $120$ & $7.6$ \\
$2304$ & $3$ & $48$ & $2.8779$ & $150$ & $4.5$ & $33.9$ & $1.5040$ & $140$ & $6.8$ \\
$4096$ & $3$ & $64$ & $2.8777$ & $180$ & $5.5$ & $45.3$ & $1.5035$ & $150$ & $8.2$ \\
$8192$ & $3$ & -- & -- & -- & -- & $64$ & $1.5034$ & $175$ & $10.4$ \\
$9216$ & $3$ & $96$ & $2.8760$ & $220$ & $7.2$ & $67.9$ & $1.5035$ & $180$ & $10.9$ \\
$16\,384$ & $3$ & $128$ & $2.8742$ & $260$ & $8.8$ & $90.5$ & $1.5029$ & $200$ & $13.1$ \\
$32\,768$ & $4$ & -- & -- & -- & -- & $128$ & $1.5026$ & $225$ & $12.3$ \\
$36\,864$ & $4$ & $192$ & $2.8727$ & $320$ & $8.7$ & $135.8$ & $1.5026$ & $230$ & $12.8$ \\
$65\,536$ & $4$ & $256$ & $2.8715$ & $370$ & $10.5$ & $181.0$ & $1.5025$ & $260$ & $15.6$ \\
$131\,072$ & $4$ & -- & -- & -- & -- & $256$ & $1.5021$ & $300$ & $19.3$ \\
\end{tabular}
\end{ruledtabular}
\end{table*}

\section{Finite-size scaling at the transition}\label{app:fss}
\subsection{Crossings and data collapse}
We begin with the first set of simulations. The curves of $\llangle Q_2\rrangle$ for two sizes are interpolated linearly in $w$, and we take the point where they cross. For neighboring sizes the crossings drift downward at small $L$, from $2.884$ to $2.867$ on the Delaunay lattice and from $1.504$ to $1.502$ on the Voronoi lattice between $L=48$ and $128$, and change little for larger $L$. The mean of the crossings for the three largest pairs gives $w_c\approx 2.867$ and $w_c\approx 1.5014$.

For the data collapse we express the curves in terms of $(w-w_c)L^{1/\nu}$ and ask how well those of different sizes agree. If $q_i$ is a value of $\llangle Q_2\rrangle$ for one size, $\epsilon_i$ its error, and $\bar q_i$ and $\bar\epsilon_i$ the values interpolated at the same $(w-w_c)L^{1/\nu}$ from the data of another size, we minimize
\begin{equation}
    \Lambda(w_c,\nu)=\frac{1}{N_{\rm p}}\sum_{i}\frac{(q_i-\bar q_i)^2}{\epsilon_i^2+\bar\epsilon_i^2},
    \label{eq:collapse}
\end{equation}
where the sum runs over all $N_{\rm p}$ points in the overlapping parts of all pairs of curves. We use $L\geq64$ and $|w-w_c|\leq0.06$ on the Delaunay lattice, and the same range relative to $w_c$ on the Voronoi lattice. This gives $w_c=2.867$ and $\nu=1.00(2)$ for the Delaunay lattice and $w_c=1.5015$ and $\nu=1.01(2)$ for the Voronoi lattice (\figref{fig:collapse}). The errors of $\nu$ include the change of the fit with the range of $w$ and with the sizes included. The value of $w_c$ is almost the same in all these fits, and its uncertainty comes from the remaining drift of the crossings. We take $w_c=2.867(3)$ and $w_c=1.5015(5)$ as our final values. These intervals contain the crossings of all neighboring sizes with $L\geq96$.

\subsection{Reweighting and the critical fugacity}
The second set gives more precise results, because averages at fugacities $w$ close to $w_0$ can be obtained from the same run by histogram reweighting~\cite{Ferrenberg1988},
\begin{equation}
    \langle O\rangle_w=\frac{\sum_t O_t\,(w/w_0)^{n_{d,t}}}{\sum_t (w/w_0)^{n_{d,t}}},
    \label{eq:reweight}
\end{equation}
where $O_t$ and $n_{d,t}$ are the values of an observable $O$ and of $n_d$ in the $t$-th measurement. This works only as long as the configurations that are typical at $w$ have been sampled at $w_0$, and we restrict it to $|\ln(w/w_0)|\leq 1.5/\sigma(n_d)$, where $\sigma(n_d)$ is the standard deviation of $n_d$ in the run. We use the ratio
\begin{equation}
    \tilde Q_2=\frac{\langle S_2^2\rangle-\langle S_4\rangle}{\langle S_2\rangle^2}
    \label{eq:Q2t}
\end{equation}
of thermal averages in place of the average of the ratio in Eq.~\eqref{eq:Q2}. This is the definition used in Refs.~\cite{Kundu2025,Pandey2026a}. It is also dimensionless and scale invariant at $w_c$, but it crosses at a lower value, which decreases with $L$ from $0.43$ to $0.37$ on the Delaunay lattice and from $0.37$ to $0.35$ on the Voronoi lattice, against $\approx 0.52$ and $\approx 0.51$ for $\llangle Q_2\rrangle$.

\figref{fig:app_fss}(a) and Table~\ref{tab:pairs} show the fugacity $w_\times$ at which the $\llangle\tilde Q_2\rrangle$ curves for sizes $L$ and $2L$ cross. On the Delaunay lattice it drifts from $2.899$ for the smallest pair to $2.868$ for the largest one, and on the Voronoi lattice, beyond the smallest pair, from $1.505$ to $1.502$. The crossings approach $w_c$ from above, and that of the largest pair lies on both lattices inside the interval found from the first set, $w_c=2.867(3)$ and $w_c=1.5015(5)$, which includes larger sizes. Since the drift has not ended, we do not quote an extrapolation to infinite size. On the Delaunay lattice a correction proportional to $1/L$ does not describe the crossings within their errors.

\begin{table}[t]
\caption{Crossings $w_\times$ of $\llangle\tilde Q_2\rrangle$ and estimates of $1/\nu$ for pairs of graphs with $N_1$ and $N_2=4N_1$ sites, that is, with linear sizes $L$ and $2L$. The errors in brackets are statistical, from $300$ bootstrap samples of the graphs.}
\label{tab:pairs}
\begin{ruledtabular}
\begin{tabular}{@{}lcccc@{}}
 & \multicolumn{2}{c}{Delaunay} & \multicolumn{2}{c}{Voronoi} \\
$N_1$, $N_2$ & $w_\times$ & $1/\nu$ & $w_\times$ & $1/\nu$ \\
\hline
$256$, $1024$ & $2.89860(61)$ & $1.0204(9)$ & $1.50324(34)$ & $0.9583(12)$ \\
$576$, $2304$ & $2.88812(41)$ & $1.0354(7)$ & $1.50469(21)$ & $0.9958(11)$ \\
$1024$, $4096$ & $2.88118(30)$ & $1.0392(7)$ & $1.50411(15)$ & $1.0071(10)$ \\
$2304$, $9216$ & $2.87462(19)$ & $1.0384(8)$ & $1.50321(11)$ & $1.0167(10)$ \\
$4096$, $16\,384$ & $2.87200(14)$ & $1.0363(8)$ & $1.50260(7)$ & $1.0197(10)$ \\
$8192$, $32\,768$ & -- & -- & $1.50227(5)$ & $1.0181(11)$ \\
$9216$, $36\,864$ & $2.86918(9)$ & $1.0324(9)$ & $1.50212(5)$ & $1.0161(11)$ \\
$16\,384$, $65\,536$ & $2.86816(7)$ & $1.0297(9)$ & $1.50190(4)$ & $1.0151(11)$ \\
$32\,768$, $131\,072$ & -- & -- & $1.50169(3)$ & $1.0122(12)$ \\
\end{tabular}
\end{ruledtabular}
\end{table}

\subsection{Critical exponents}
\begin{figure*}[t]
    \centering
    \includegraphics[width=0.46\textwidth]{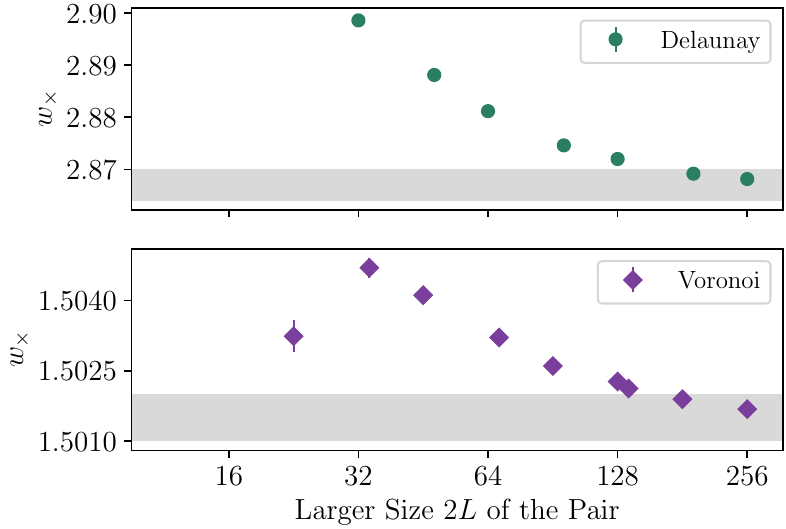}\hfill
    \includegraphics[width=0.46\textwidth]{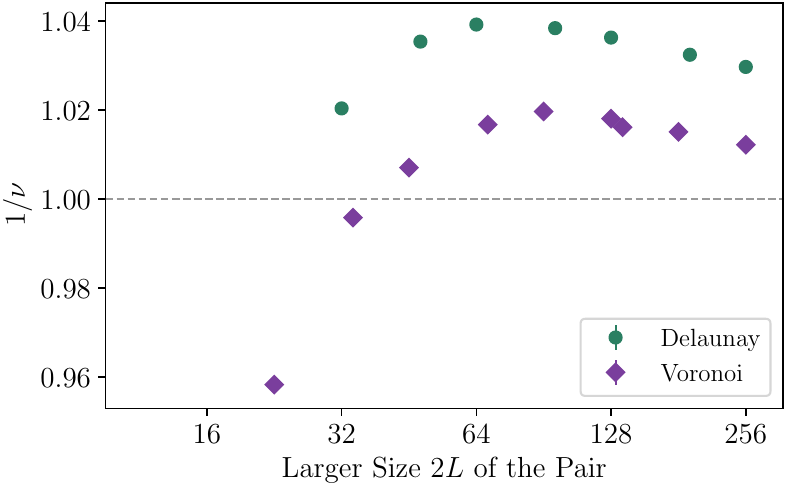}\\
    \makebox[0.46\textwidth]{(a)}\hfill\makebox[0.46\textwidth]{(b)}\\[4pt]
    \includegraphics[width=0.46\textwidth]{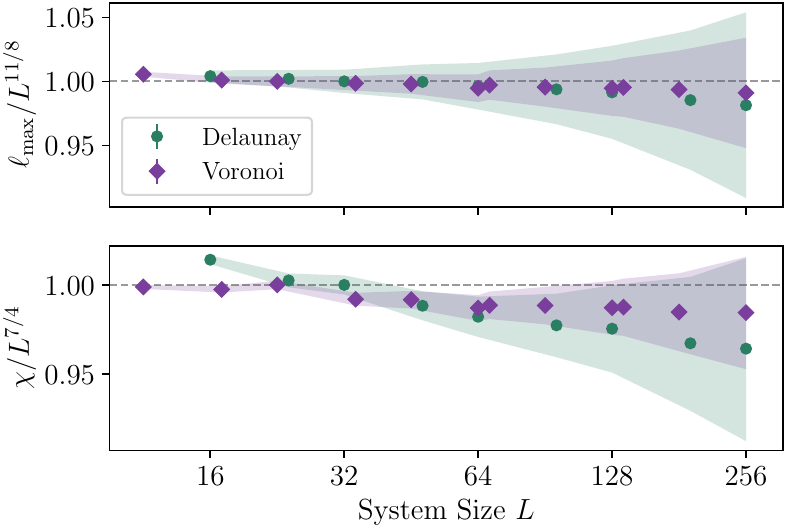}\hfill
    \includegraphics[width=0.46\textwidth]{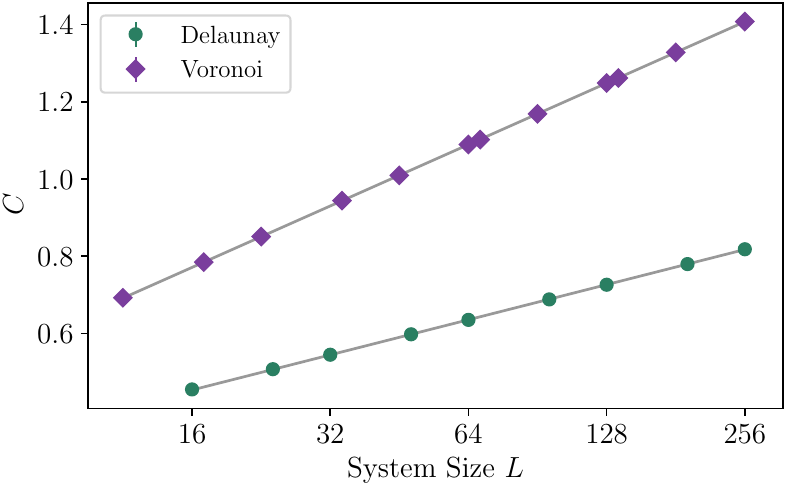}\\
    \makebox[0.46\textwidth]{(c)}\hfill\makebox[0.46\textwidth]{(d)}
    \caption{Finite-size scaling at the transition, from $1024$ graphs per size. (a) Fugacity $w_\times$ at which the $\llangle\tilde Q_2\rrangle$ curves for sizes $L$ and $2L$ cross, plotted against the larger size $2L$. The gray band is the interval of $w_c$ quoted in Table~\ref{tab:exponents}. (b) Estimates of the inverse correlation-length exponent $1/\nu$ from the same pairs. The dashed line is the Ising value. (c) Mean length $\ell_{\max}$ of the largest loop and worm susceptibility $\chi$ at $w_c$, divided by the powers of $L$ expected for the Ising model and normalized at $N=1024$ sites. The shaded bands show the change across the $w_c$ interval. (d) Fluctuation $C$ of the number of dimers per site at $w_c$. The lines are fits to $C_0+C_1\ln L$ for $N\geq1024$. Error bars are mostly smaller than the symbols.}
    \label{fig:app_fss}
\end{figure*}

The slope $D_L=\partial\llangle \tilde Q_2\rrangle/\partial \ln w$ grows as $L^{1/\nu}$. We evaluate it at the crossing of each pair of sizes, where
\begin{equation}
    \frac{1}{\nu}=\frac{\ln\,(D_{2L}/D_L)}{\ln 2},
    \label{eq:quotient}
\end{equation}
so that this estimate of $\nu$ does not rely on an assumed value of $w_c$. The results are shown in \figref{fig:app_fss}(b) and Table~\ref{tab:pairs}, and Table~\ref{tab:exponents} gives their range for the pairs with $N_1\geq1024$. They lie a few percent above $1$, well outside their statistical errors, and they still change with $L$. On both lattices they pass through a maximum and decrease toward $1$ for the largest sizes. The data collapse gives $1/\nu=1.00(2)$ on the Delaunay and $0.99(2)$ on the Voronoi lattice. It fits a single exponent to all sizes from $L=64$ to $512$, so it does not show how the effective exponent changes with $L$, and its error is comparable to the deviations from $1$ in Table~\ref{tab:pairs}.

The other two exponents follow from the growth of two quantities at $w_c$,
\begin{equation}
    \llangle\ell_{\max}\rrangle\propto L^{\theta_c},\qquad \chi\propto L^{2-\eta}.
    \label{eq:powers}
\end{equation}
Here $\ell_{\max}$ is the length of the largest loop, and the worm susceptibility $\chi$ is the mean number of moves of a worm between its creation and its closure, counting zero moves for a worm that is not started. The second law can be understood as follows. We can write
\begin{equation}
    \chi=\sum_{\br}G(\br),
    \label{eq:chi}
\end{equation}
where $G(\br)$ is the mean number of times per worm that the head is found at separation $\br$ from the tail. $G(\br)$ is proportional to the correlation function of the two defects, which decays with the distance $r$ as $r^{-\eta}$ at the critical point, and the sum over a system of size $L$ then grows as $L^{2-\eta}$. \figref{fig:app_fss}(c) shows both quantities divided by the powers of $L$ expected for the Ising model.

The values of $\theta_c$ and $2-\eta$ in Table~\ref{tab:exponents} are fits for $N\geq 1024$ at fixed $w$. Their uncertainty is dominated by that of $w_c$, so the quoted errors span the values obtained across the $w_c$ interval. At the central value of $w_c$ the power-law fits have $\chi^2=39.5$ and $96.1$ for $5$ degrees of freedom on the Delaunay lattice, for $\ell_{\max}$ and $\chi$ respectively, and $\chi^2=10.7$ and $67.7$ for $8$ degrees of freedom on the Voronoi lattice. Except for $\ell_{\max}$ on the Voronoi lattice, corrections to scaling are therefore larger than the statistical errors. Their effect on the exponents is small, since leaving out also the sizes with $N<4096$ changes $\theta_c$ and $2-\eta$ by at most $0.003$. A second estimate of $\theta_c$ comes from $\llangle S_2\rrangle/N$, which grows as $L^{2\theta_c-2}$ because $S_2$ is dominated by the largest loops. It gives $\theta_c=1.36(2)$ on the Delaunay and $1.37(1)$ on the Voronoi lattice, in agreement with the values from $\ell_{\max}$. At the central value of $w_c$ all these exponents lie within about $1\%$ of the Ising values $\theta_c=11/8$ and $2-\eta=7/4$, and the Ising values lie inside the quoted errors.

\subsection{Fluctuation of the number of dimers}
The fourth quantity is the fluctuation of the number of dimers per site,
\begin{equation}
    C=\frac{\llangle n_d^2\rrangle_c}{N},
    \label{eq:C}
\end{equation}
where $\llangle n_d^2\rrangle_c$ is the thermal variance $\langle n_d^2\rangle-\langle n_d\rangle^2$ averaged over graphs. Since $\ln w$ couples to $n_d$ in the way the inverse temperature couples to the energy, $C$ is the analog of the specific heat. \figref{fig:app_fss}(d) shows that it follows
\begin{equation}
    C\simeq C_0+C_1\ln L,
    \label{eq:Clog}
\end{equation}
with constants $C_0$ and $C_1$, to within $0.1\%$ for $N\geq1024$. The statistical errors are smaller still on the Delaunay lattice, where the fit has $\chi^2=41.8$ for $5$ degrees of freedom, so that corrections to the logarithm are visible there. On the Voronoi lattice it has $\chi^2=5.9$ for $8$ degrees of freedom. If we describe the growth between $L$ and $2L$ by a power law instead, its exponent falls steadily with $L$, from $0.26$ to $0.17$ on the Delaunay and from $0.30$ to $0.17$ on the Voronoi lattice, as expected for a logarithm. If $\ln L$ in Eq.~\eqref{eq:Clog} is replaced by a power $L^x$, the best value of $x$ lies between $-0.03$ and $0.03$ when $w_c$ is varied within its error. As on the triangular and kagome lattices~\cite{Pandey2026a}, a power law with such a small exponent cannot be excluded from this observable alone. The errors of $C_1$ in Table~\ref{tab:exponents}, like those of $\theta_c$ and $2-\eta$, span the values obtained across the $w_c$ interval.

\section{Critical fugacity of individual graphs}\label{app:disorder}
\subsection{Definition and statistical error}
In a finite system the transition is rounded, and the critical fugacity of a single graph has to be defined through some criterion. We define $w_{c,g}$ as the fugacity at which $\tilde Q_2$ of the graph $g$ alone equals a fixed value,
\begin{equation}
    \tilde Q_{2,g}(w_{c,g})=Q^* ,
    \label{eq:wcg}
\end{equation}
with $Q^*=0.40$ (Delaunay) and $0.37$ (Voronoi), which lie within the range of the crossing values. Every graph has such a point within its reweighting window.

The values of $\ln w_{c,g}$ scatter for two reasons, the disorder and the statistical error of each run. To separate them we use the two independent runs of each graph, whose statistical errors are uncorrelated. If $x_g^{(1)}$ and $x_g^{(2)}$ are the two estimates of $\ln w_{c,g}$, their covariance over the graphs contains only the disorder,
\begin{equation}
    \sigma_{\rm dis}^2=\mathrm{Cov}\big(x_g^{(1)},x_g^{(2)}\big).
    \label{eq:cov}
\end{equation}
The errors of $\sigma_{\rm dis}$ are obtained from $4000$ bootstrap samples of the graphs. The statistical error $\epsilon$ of a single run, estimated with the jackknife method with $40$ blocks, is $25$--$31\%$ of $\sigma_{\rm dis}$ at every size. If we instead take the variance of the mean of the two runs over the graphs and subtract $\epsilon^2/2$ from it, we find the same $\sigma_{\rm dis}$ to within $0.2\%$.

\subsection{Decay of the spread with the system size}
Table~\ref{tab:spread} lists the results for all sizes. For $N\geq 1024$, a constant fits $L\sigma_{\rm dis}$ with $\chi^2=6.4$ for $6$ degrees of freedom (Delaunay) and $\chi^2=7.6$ for $9$ degrees of freedom (Voronoi), and fits of
\begin{equation}
    \sigma_{\rm dis}\propto L^{-y}
    \label{eq:spread}
\end{equation}
with a free exponent $y$ give $y=1.029(13)$ and $y=1.015(10)$, both close to $y=d/2=1$. The Barghathi--Vojta form, $y=3/2$, gives $\chi^2\approx 1200$ and $2000$ for the same sizes. In a periodic sample the mean of $k$ does not fluctuate at all, so the form $L^{-3/2}$, which holds for blocks, is the largest spread that the mean of $k$ could cause. For the local critical temperature of the Ising model on random Voronoi--Delaunay lattices, Barghathi and Vojta found a spread that decreases with the block size with the exponent $1.56(7)$, close to $3/2$~\cite{Barghathi2014}. They considered blocks inside a larger lattice, where the mean of $k$ does fluctuate, whereas our samples are whole periodic lattices, so the two exponents cannot be compared directly. With the smallest sizes included, the Delaunay spread falls slightly faster, with $y=1.067(9)$. The result does not depend on the precise choice of $Q^*$. When $Q^*$ is raised or lowered by $0.03$, $y$ changes by less than $0.01$ for $N\geq1024$, and the form with $y=3/2$ remains excluded.

\begin{table*}[t]
\caption{Disorder fluctuations of the critical fugacity from $1024$ graphs per size. $\sigma_{\rm dis}$ is the spread of $\ln w_{c,g}$ over graphs, $b$ the slope of $\ln w_{c,g}$ against the variance of $k$, $\rho$ the correlation coefficient of the two, and the last column of each lattice is $\sigma_{\rm dis}$ as a percentage of the width of the critical region.}
\label{tab:spread}
\begin{ruledtabular}
\begin{tabular}{@{}ccccccccccc@{}}
 & \multicolumn{5}{c}{Delaunay} & \multicolumn{5}{c}{Voronoi} \\
$N$ & $L$ & $L\sigma_{\rm dis}$ & $b$ & $\rho$ & Ratio ($\%$) & $L$ & $L\sigma_{\rm dis}$ & $b$ & $\rho$ & Ratio ($\%$) \\
\hline
$256$ & $16$ & $0.0867(19)$ & $-0.0308(5)$ & $-0.90$ & $0.92$ & $11.3$ & $0.0551(12)$ & $-0.0175(4)$ & $-0.83$ & $1.05$ \\
$576$ & $24$ & $0.0839(19)$ & $-0.0283(4)$ & $-0.91$ & $0.89$ & $17.0$ & $0.0538(13)$ & $-0.0179(3)$ & $-0.85$ & $1.01$ \\
$1024$ & $32$ & $0.0766(18)$ & $-0.0271(4)$ & $-0.90$ & $0.82$ & $22.6$ & $0.0542(13)$ & $-0.0181(3)$ & $-0.87$ & $1.00$ \\
$2304$ & $48$ & $0.0742(18)$ & $-0.0264(4)$ & $-0.91$ & $0.80$ & $33.9$ & $0.0522(12)$ & $-0.0178(3)$ & $-0.87$ & $0.97$ \\
$4096$ & $64$ & $0.0735(18)$ & $-0.0257(4)$ & $-0.91$ & $0.81$ & $45.3$ & $0.0511(11)$ & $-0.0172(3)$ & $-0.87$ & $0.95$ \\
$8192$ & -- & -- & -- & -- & -- & $64$ & $0.0505(12)$ & $-0.0171(3)$ & $-0.88$ & $0.95$ \\
$9216$ & $96$ & $0.0733(16)$ & $-0.0254(4)$ & $-0.90$ & $0.82$ & $67.9$ & $0.0511(12)$ & $-0.0172(3)$ & $-0.88$ & $0.96$ \\
$16\,384$ & $128$ & $0.0717(16)$ & $-0.0260(4)$ & $-0.90$ & $0.81$ & $90.5$ & $0.0505(13)$ & $-0.0171(3)$ & $-0.88$ & $0.96$ \\
$32\,768$ & -- & -- & -- & -- & -- & $128$ & $0.0526(12)$ & $-0.0178(3)$ & $-0.90$ & $1.00$ \\
$36\,864$ & $192$ & $0.0711(18)$ & $-0.0255(4)$ & $-0.90$ & $0.81$ & $135.8$ & $0.0512(12)$ & $-0.0173(3)$ & $-0.88$ & $0.97$ \\
$65\,536$ & $256$ & $0.0724(17)$ & $-0.0255(4)$ & $-0.90$ & $0.83$ & $181.0$ & $0.0510(11)$ & $-0.0173(3)$ & $-0.89$ & $0.97$ \\
$131\,072$ & -- & -- & -- & -- & -- & $256$ & $0.0508(12)$ & $-0.0174(3)$ & $-0.88$ & $0.97$ \\
\end{tabular}
\end{ruledtabular}
\end{table*}

\begin{figure*}[t]
    \centering
    \includegraphics[width=0.46\textwidth]{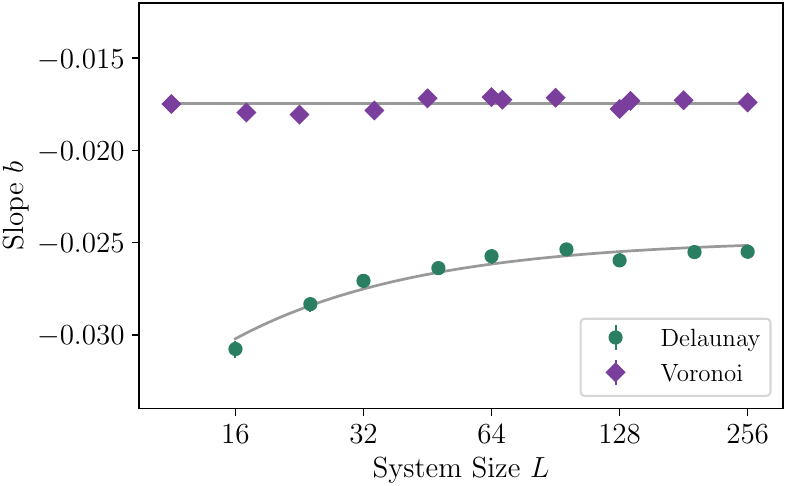}\hfill
    \includegraphics[width=0.46\textwidth]{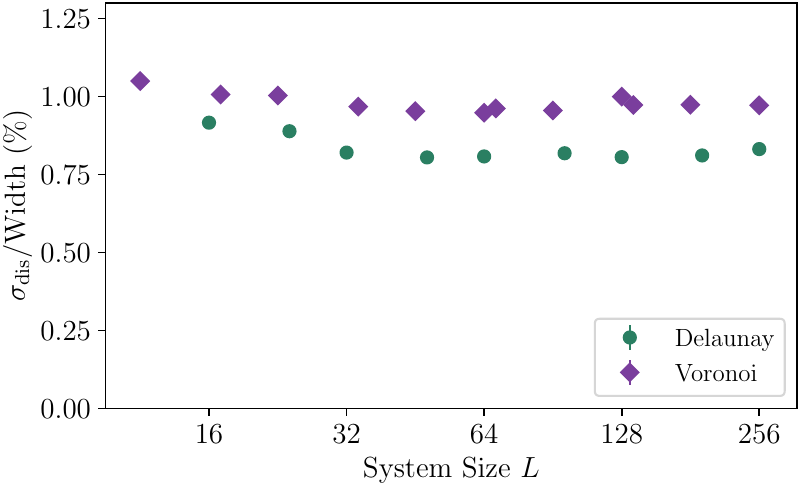}\\
    \makebox[0.46\textwidth]{(a)}\hfill\makebox[0.46\textwidth]{(b)}
    \caption{(a) Slope $b$ of $\ln w_{c,g}$ against the variance of $k$, where $w_{c,g}$ is the critical fugacity of graph $g$. The lines are the fits $b=b_\infty+c/L$ (Delaunay) and $b$ constant (Voronoi). (b) Spread $\sigma_{\rm dis}$ of $\ln w_{c,g}$ over graphs as a percentage of the width of the critical region. Error bars in both panels are statistical, from a bootstrap over the $1024$ graphs of each size.}
    \label{fig:app_disorder}
\end{figure*}

To judge how strongly the disorder affects the transition, we compare the spread with the width of the critical region, which we define as the interval of $\ln w$ over which $\llangle\tilde Q_2\rrangle$ would change by $1$ at its slope at the transition, $(\partial\llangle \tilde Q_2\rrangle/\partial\ln w)^{-1}$. $\sigma_{\rm dis}$ is $0.80$--$0.92\%$ of it on the Delaunay and $0.95$--$1.05\%$ on the Voronoi lattice [\figref{fig:app_disorder}(b)]. The spread of the observables themselves leads to the same conclusion. At the simulated fugacity $w_0$ the standard deviation over graphs, obtained from the covariance of the two runs like $\sigma_{\rm dis}$, is $2.1$--$2.8\%$ of the mean for $\ell_{\max}$ and $1.5$--$2.6\%$ for $\chi$. The effect of the disorder on the transition is therefore weak at all sizes studied.

\subsection{Correlation with the variance of the coordination number}
The correlation coefficient $\rho$ between $\ln w_{c,g}$ and the variance of $k$ lies between $-0.90$ and $-0.91$ on the Delaunay and between $-0.83$ and $-0.90$ on the Voronoi lattice. We describe this dependence by the linear relation
\begin{equation}
    \delta\ln w_{c,g}\simeq b\,\delta(\mathrm{Var}\,k),
    \label{eq:slope}
\end{equation}
where $\delta$ denotes the deviation of a graph from the mean over all graphs of the same size, as in \figref{fig:corr}. The slope $b$ is shown in \figref{fig:app_disorder}(a). On the Voronoi lattice it does not depend on $L$, and a constant $b=-0.0175(1)$ fits all sizes ($\chi^2=12.6$ for $11$ degrees of freedom). On the Delaunay lattice it decreases in magnitude with $L$ and levels off, and the form $b=b_\infty+c/L$, with constants $c$ and $b_\infty=-0.0248$, fits all sizes ($\chi^2=7.9$ for $7$ degrees of freedom). The faster decrease of the Delaunay spread at the smallest sizes has the same origin.

\begin{table*}[t]
\caption{Simulations of the Archimedean lattices. $L$ is the number of unit cells in each direction, and the last three columns give the equilibration, the separation of successive measurements and the number of measurements of each run at each $w$. Equilibration and separation are in numbers of worms, lists refer to the sizes in the order given, and a range of $L$ stands for all sizes used within it. $\tau_{S_2}$ is the integrated autocorrelation time of $S_2$, measured in two separate runs for each $L$ and $w$. On the five lattices that contain triangles, $w$ covers an interval of width $0.10$ around $w_c$, and the sizes are $L=16$ to $128$ for the elongated triangular lattice and $L=12$ to $96$ for the four others.}
\label{tab:archruns}
\begin{ruledtabular}
\begin{tabular}{@{}lllcclll@{}}
Lattice & $L$ & $w$ & Points & Runs & Equilibration & Separation & Meas. \\
\hline
Five lattices & $12$, $16$, $24$, $32$ & around $w_c$ & $11$ & $24$ & $20\,000$ & $50$, $60$, $80$, $100$ & $3000$ \\
with triangles & $48$, $64$ & around $w_c$ & $11$ & $24$ & $20\,000$ & $150$, $200$ & $3000$ \\
 & $96$, $128$ & around $w_c$ & $11$ & $24$ & $30\,000$, $40\,000$ & $300$, $400$ & $3000$ \\
\hline
Truncated square & $16$, $24$, $32$ & $0.30$--$0.70$ & $15$ & $16$ & $20\,000$ & $20$, $30$, $50$ & $4000$ \\
 & $48$, $64$ & $0.30$--$0.70$ & $15$ & $16$ & $30\,000$, $40\,000$ & $80$, $120$ & $4000$ \\
 & $96$, $128$ & $0.30$--$0.70$ & $15$ & $16$ & $50\,000$, $60\,000$ & $200$, $300$ & $4000$ \\
 & $192$ & $0.30$--$0.70$ & $15$ & $16$ & $80\,000$ & $450$ & $4000$ \\
 & $256$ & $0.30$--$0.70$ & $13$ & $16$ & $20\,000$ & $30$ & $9000$ \\
 & $16$--$64$ & $0.51$--$0.61$ & $11$ & $36$ & $20\,000$ & $20$ & $45\,000$ \\
 & $96$ & $0.51$--$0.61$ & $11$ & $36$ & $20\,000$ & $25$ & $34\,000$ \\
 & $128$, $192$ & $0.51$--$0.61$ & $11$ & $36$ & $20\,000$ & $30$ & $28\,000$ \\
 & $256$ & $0.51$--$0.61$ & $11$ & $36$ & $20\,000$ & $30$ & $16\,000$ \\
\hline
Truncated & $8$, $12$ & $0.05$--$0.60$ & $21$ & $8$ & $20\,000$ & $50$, $100$ & $35\,000$, $30\,000$ \\
trihexagonal & $16$ & $0.05$--$0.60$ & $21$ & $8$ & $20\,000$ & $200$ & $20\,000$ \\
 & $24$--$64$ & $0.05$--$0.60$ & $21$ & $8$ & $15\tau_{S_2}$ & $2.5\tau_{S_2}$ & $1000$ \\
 & $8$--$32$ & $0.80$--$4.40$ & $19$ & $8$ & $15\tau_{S_2}$ & $2.5\tau_{S_2}$ & $500$ \\
 & $48$, $64$ & $0.80$--$4.40$ & $19$ & $8$ & $400\,000$ & $4000$ & $500$ \\
\end{tabular}
\end{ruledtabular}
\end{table*}

According to \eqnref{eq:slope}, the part of the spread carried by the variance of $k$ is $|b|\,\sigma_{\mathrm{Var}\,k}$, where $\sigma_{\mathrm{Var}\,k}$ is the standard deviation of this variance over graphs. It accounts for $83$--$86\%$ of $\sigma_{\rm dis}^2$ on the Delaunay and for $71$--$84\%$ on the Voronoi lattice. These fractions are larger than $\rho^2$, because the statistical error of $w_{c,g}$ reduces the correlation coefficient but is removed from $\sigma_{\rm dis}$. Since $b$ tends to a constant and $\sigma_{\mathrm{Var}\,k}$ decreases as $L^{-1}$, this part decreases as $L^{-1}$ at large $L$, and the spread as a whole cannot decrease faster.

\section{Archimedean lattices}\label{app:arch}
\subsection{Critical fugacities}
We used the same worm algorithm on $L\times L$ unit cells with periodic boundary conditions. Here $L$ is the number of unit cells in each direction, so that a lattice with $n_s$ sites per unit cell has $N=n_sL^2$ sites. There is no disorder, and the average over graphs is replaced by an average over independent runs. Table~\ref{tab:archruns} lists the parameters of all runs, with their lengths in numbers of worms. Table~\ref{tab:archcross} gives the sizes and the crossings of $Q_2$ for the three largest pairs of neighboring sizes. On the five lattices that contain triangles, their mean is the $w_c$ of Table~\ref{tab:archimedean}, and its error combines a bootstrap over the independent runs with the scatter of the three crossings. The truncated square lattice is discussed below.

\begin{figure*}[p]
    \centering
    \includegraphics[width=0.94\textwidth]{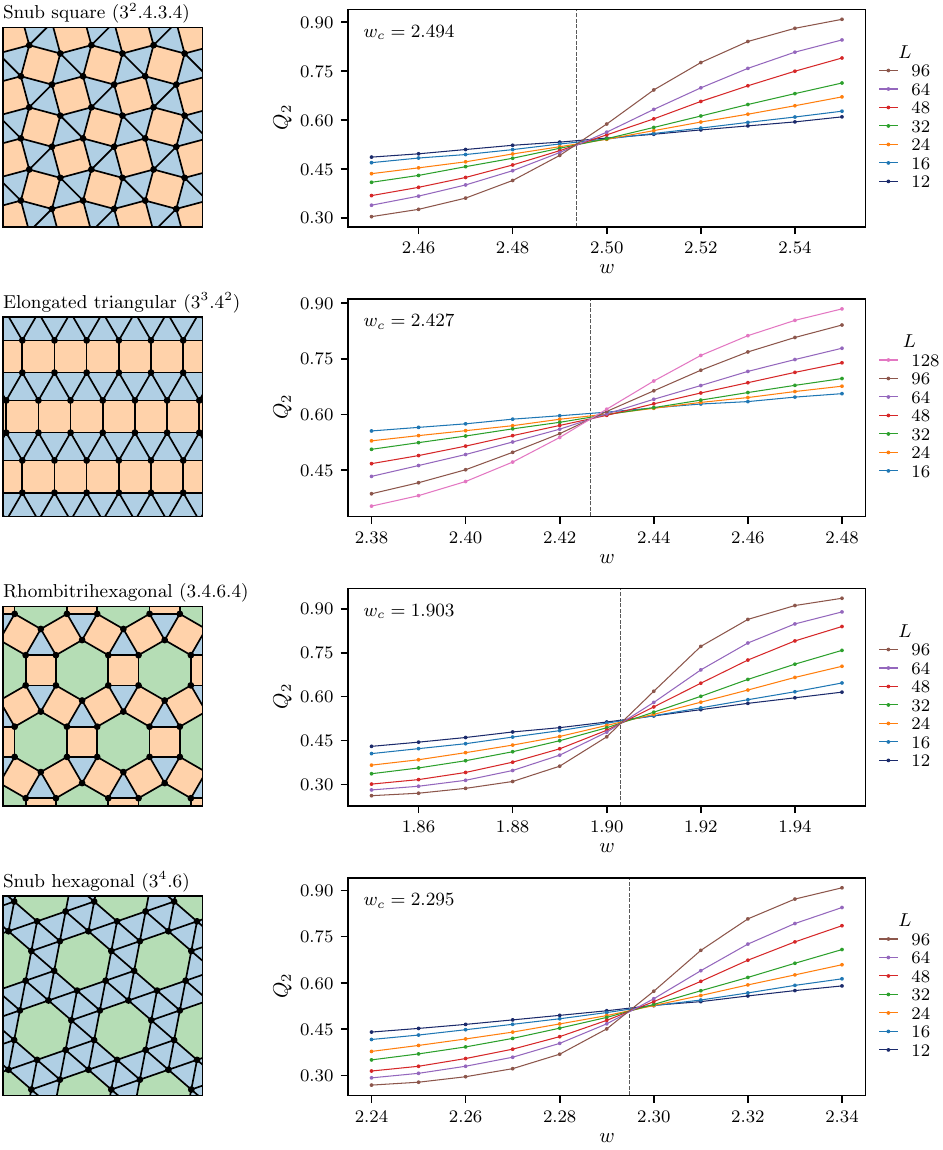}
    \caption{Archimedean lattices with $z>3$ (left) and $Q_2$ on the same lattice as a function of the dimer fugacity $w$ (right), for $L\times L$ unit cells. The faces of each lattice are colored by their number of sides, and the numbers in brackets give the vertex configuration. The dashed lines mark the critical fugacities $w_c$ of Table~\ref{tab:archimedean}. Error bars are standard errors over $24$ independent runs and are mostly smaller than the symbols.}
    \label{fig:app_arch}
\end{figure*}
\begin{figure*}[t!]
    \centering
    \includegraphics[width=0.87\textwidth]{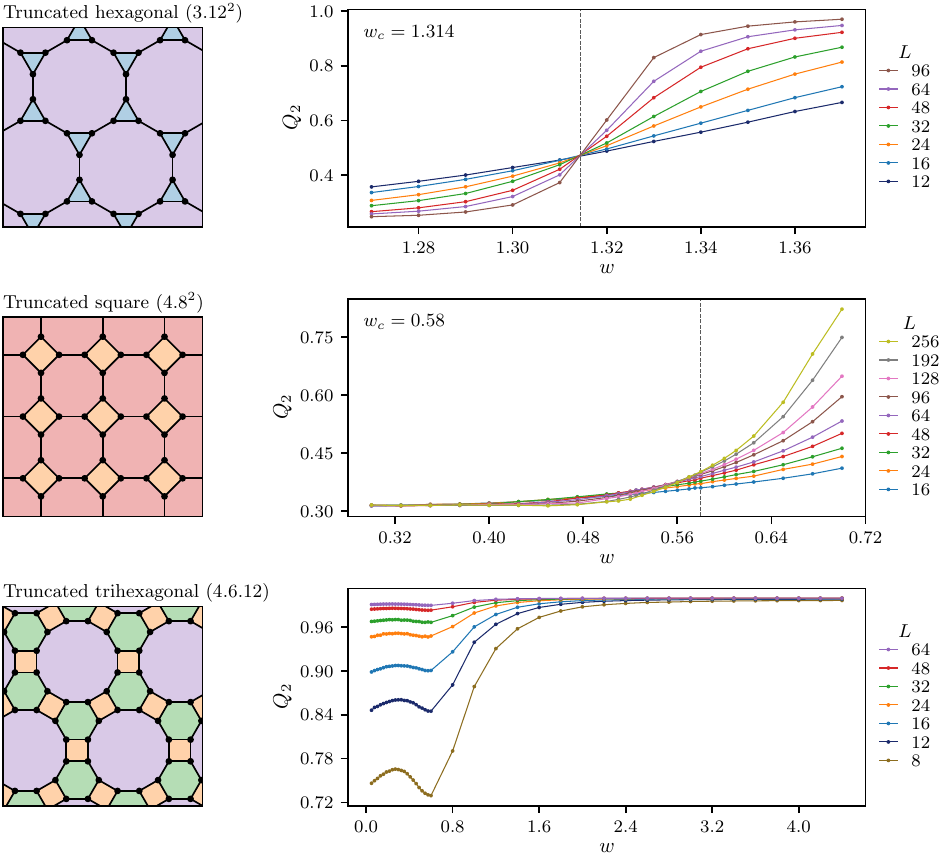}
    \caption{Same as \figref{fig:app_arch} for the three Archimedean lattices with $z=3$. The curves of the truncated trihexagonal lattice do not cross, so no $w_c$ is marked. The averages are over $24$ runs for the truncated hexagonal, $16$ or $36$ runs for the truncated square (Table~\ref{tab:archruns}) and $8$ runs for the truncated trihexagonal lattice.}
    \label{fig:app_arch2}
\end{figure*}
\figref{fig:app_arch} and \figref{fig:app_arch2} show the curves of $Q_2$ next to a drawing of each lattice. On the five lattices that contain triangles the curves for different sizes cross close to a single point, and the crossings of the three largest pairs of sizes differ by at most $0.0015$ on each lattice (Table~\ref{tab:archcross}). The value of $Q_2$ at the crossing lies between $0.47$ and $0.59$ for the largest sizes. These values are not expected to agree, since the value at the crossing depends on the shape of the periodic sample, which is not the same for all these lattices, and corrections due to the finite size also contribute.

\subsection{Truncated square lattice}
On the truncated square lattice the critical fugacity can be determined only to within about $2\%$. The curves almost coincide in the long-loop phase, where at $w=0.3$ we find $Q_2\approx0.315$ for all sizes within the errors, and they separate only slowly as $w$ increases. A small error of $Q_2$ therefore becomes a large error of the crossing, which is why we used many more measurements here. We determine the crossings from a quadratic fit in $w$ to the difference between the curves of two sizes. They drift upward over the whole range of sizes, for example from $0.522(1)$ for $L=32$ and $64$ to $0.567(1)$ for $L=128$ and $256$, so that their mean would underestimate $w_c$. We therefore extrapolate the crossings of the sizes $L$ and $2L$ with the form $w_c+AL^{-\omega}$, where $A$ and $\omega$ are fit parameters. Depending on the smallest size included, this gives values of $w_c$ between $0.574$ and $0.578$, and a common fit of all curves near the crossing gives values between $0.578$ and $0.582$. We take $w_c=0.58(1)$. The error is much larger than on the other lattices because the drift has not ended at the largest size. For the same reason we do not quote critical exponents. At $w=0.58$ the slope $\partial Q_2/\partial w$ grows by a factor of $1.63(2)$ from $L=16$ to $32$ and of only $1.43(1)$ from $L=128$ to $256$, whereas a transition with $\nu=1$ would give a factor of $2$ at large $L$. Our data therefore do not determine the universality class on this lattice.

\begin{table}[h!]
\caption{Crossings $w_\times$ of $Q_2$ for the three largest pairs of neighboring sizes on the Archimedean lattices, in order of increasing $L$. $n_s$ is the number of sites per unit cell, and the sizes are $12$, $16$, $24$, $32$, $48$, $64$, $96$, $128$, $192$ and $256$ up to the largest $L$ given, starting from $16$ for the elongated triangular and truncated square lattices. The errors in brackets are statistical.}
\label{tab:archcross}
\begin{ruledtabular}
\begin{tabular}{@{}lccccc@{}}
Lattice & $n_s$ & $L$ & \multicolumn{3}{c}{$w_\times$} \\
\hline
Snub square & $4$ & $96$ & $2.4938(5)$ & $2.4941(8)$ & $2.4926(4)$ \\
Elongated tri. & $2$ & $128$ & $2.4272(8)$ & $2.4265(6)$ & $2.4263(8)$ \\
Rhombitrihex. & $6$ & $96$ & $1.9032(4)$ & $1.9030(4)$ & $1.9029(2)$ \\
Snub hexagonal & $6$ & $96$ & $2.2952(6)$ & $2.2955(5)$ & $2.2940(3)$ \\
Trunc. hexagonal & $6$ & $96$ & $1.3140(2)$ & $1.3148(3)$ & $1.3143(2)$ \\
Trunc. square & $4$ & $256$ & $0.5619(14)$ & $0.5644(9)$ & $0.5714(13)$ \\
\end{tabular}
\end{ruledtabular}
\end{table}

\subsection{Truncated trihexagonal lattice}
On the truncated trihexagonal lattice we studied $w$ from $0.05$ to $4.4$ for up to $49\,152$ sites ($L=64$), with $8$ independent runs at each $w$. $Q_2$ increases with $L$ at every one of these fugacities, and the curves for different sizes never cross. For every pair of neighboring sizes and every $w$ the increase is more than ten times its statistical error. Even at $w=0.05$, where dimers are strongly suppressed, $Q_2$ grows from $0.746$ for $L=8$ to $0.991$ for $L=64$. $Q_2$ therefore approaches $1$ at every fugacity studied, whereas in a long-loop phase it would tend to a constant below $1$, and the system is in the short-loop phase. The same behavior is found at $w=0$, where only loops remain. There the empty bonds form a dimer covering, which we sample with a separate worm algorithm for dimers~\cite{Sandvik2006}, and $Q_2$ grows from $0.841$ for $L=12$ to $0.991$ for $L=64$.

A possible reason is the following. Every site of this lattice belongs to exactly one square. When all four outer bonds of a square are occupied by loops, the loops can pass through the square in two ways, along the two sides shared with hexagons or along the two sides shared with dodecagons. On the truncated square lattice the two ways are related by a rotation of the lattice and are equally likely, and the loops are critical at $w=0$~\cite{Jacobsen1999}. On the truncated trihexagonal lattice no symmetry relates them. One of them is then favored, and the loops can remain short. This is a qualitative picture and not a proof.

\end{document}